\documentclass{article}

\usepackage[12pt]{extsizes}
\usepackage[utf8]{inputenc}
\usepackage{amsmath}
\usepackage{amssymb}
\usepackage{amsthm}
\usepackage{amsfonts}
\usepackage[numbers,sort&compress]{natbib}
\usepackage{graphicx}
\usepackage{lipsum}
\usepackage{enumitem}
\usepackage[font=footnotesize,labelfont=bf]{caption}
\usepackage{mdframed}
\usepackage{authblk}
\usepackage{longtable}
\usepackage{subfigure}
\usepackage[subfigure]{tocloft}
\usepackage[dvipsnames,table]{xcolor}
\usepackage[hidelinks]{hyperref}
\usepackage{mathtools}
\usepackage{relsize}
\usepackage{multirow}
\usepackage{booktabs}
\usepackage{tabularx}
\usepackage{bbding}
\usepackage{listings}
\usepackage{xspace}
\usepackage[ruled,vlined]{algorithm2e}
\usepackage{multirow}
\usepackage[p,osf]{cochineal}
\usepackage[scale=.95,type1]{cabin}
\usepackage[cochineal,bigdelims,cmintegrals,vvarbb]{newtxmath}
\usepackage[zerostyle=c,scaled=.94]{newtxtt}
\usepackage[cal=boondoxo]{mathalfa}
\usepackage{microtype}
\usepackage{multirow}
\usepackage{adjustbox}
\usepackage{etoolbox}
\usepackage{csquotes}
\usepackage{siunitx}
\usepackage{makecell}
\usepackage{colortbl}
\usepackage{array}
\usepackage{pifont}
\usepackage[T1]{fontenc}
\usepackage{textcomp}

\usepackage{caption}
\usepackage{geometry}
\definecolor{myurlcolor}{HTML}{123463}
\definecolor{dc_color}{RGB}{230, 245, 244}
\definecolor{ds_color}{RGB}{195, 230, 227}
\definecolor{ms_color}{RGB}{150, 214, 209}
\hypersetup{
    colorlinks=true,
    linkcolor=red,
    filecolor=black,      
    urlcolor=black,
    citecolor=blue
}

\apptocmd{\thebibliography}{\raggedright}{}{}

\makeatletter
\patchcmd{\@maketitle}{\LARGE \@title}{\fontsize{30}{19.2}\selectfont\@title}{}{}
\makeatother
\usepackage{cleveref}
\Crefname{section}{Sec.}{Secs.}
\Crefname{equation}{Eq.}{Eqs.}
\Crefname{figure}{Fig.}{Figs.}
\Crefname{tabular}{Tab.}{Tabs.}

\usepackage{amsmath,amsfonts,bm}

\def\eqref#1{equation~\ref{#1}}

\DeclareMathAlphabet{\mathsfit}{\encodingdefault}{\sfdefault}{m}{sl}
\SetMathAlphabet{\mathsfit}{bold}{\encodingdefault}{\sfdefault}{bx}{n}

\usepackage{setspace}
\usepackage{lineno}
\usepackage{ragged2e}
\newcolumntype{L}[1]{>{\RaggedRight\arraybackslash}p{#1}}
\usepackage[normalem]{ulem}
\usepackage{inconsolata}
\usepackage{bbm}

\definecolor{lstbg}{HTML}{FBFBFB}
\definecolor{lstframe}{HTML}{D0D0D0}
\definecolor{lstnum}{HTML}{6E6E6E}
\definecolor{lstcom}{HTML}{2E7D32}
\definecolor{hcFunc}{HTML}{E7F3EA}
\definecolor{hcSmell}{HTML}{FDECEC}
\definecolor{hcSyntax}{HTML}{EAF0FF}
\definecolor{bestFunc}{HTML}{BFE3C6}
\definecolor{bestSmell}{HTML}{F7B7B7}
\definecolor{bestSyntax}{HTML}{BFD1FF}

\lstdefinelanguage{R}{
  morekeywords={if,else,repeat,while,function,for,in,next,break,
    TRUE,FALSE,NULL,NA,NaN,Inf,
    library,require,source,setwd,
    return,stop,warning,message,
    data.frame,matrix,list,c,rep,seq,length,nrow,ncol,dim,
    read.table,read.csv,write.csv,saveRDS,readRDS},
  sensitive=true,
  morecomment=[l]{\#},
  morestring=[b]"
}
\lstdefinestyle{rcode}{language=R, keywordstyle=\bfseries,
  commentstyle=\itshape\color{lstcom}}
\lstdefinestyle{stderr}{numbers=none, basicstyle=\ttfamily\footnotesize,
  backgroundcolor=\color{lstbg}, frame=single}

\newcommand{\methodn}{\textsc{RBioBench}}
\newcommand{\method}{\textsc{\methodn}\xspace}

\makeatletter
\renewcommand{\appendix}{%
  \par
  \setcounter{section}{0}
  \setcounter{subsection}{0}
  \renewcommand{\thesection}{\arabic{section}}%
  \renewcommand{\theHsection}{supp.\arabic{section}}%
  \def\@seccntformat##1{%
    \ifcsname rbb@suppfmt@##1\endcsname
      \csname rbb@suppfmt@##1\endcsname
    \else
      \csname the##1\endcsname\quad
    \fi}%
  \renewcommand\section{\@startsection{section}{1}{\z@}%
    {-3.5ex \@plus -1ex \@minus -.2ex}{2.3ex \@plus.2ex}%
    {\normalfont\Large\bfseries\raggedright}}%
}
\def\rbb@suppfmt@section{Supplementary Note\nobreakspace\thesection\space$|$\space}
\makeatother

\graphicspath{{fig/}}

\DeclareCaptionLabelSeparator{nbar}{\space$|$\space}
\title{\LARGE\textbf{RBioBench: an execution-based benchmark for biomedical R code generation}}

\author[1,2,4]{Xihao Piao}
\author[3]{Dong Wang}
\author[1,2]{Ziwei Yang}
\author[5,6]{Zhenyu He}
\author[3]{Zhao Tian}
\author[7]{Yilong Zhang}
\author[1]{Erick Scott}
\author[8]{Jiacheng Lin}
\author[5]{Lingwei Zhu}
\author[3]{Junjie Chen}
\author[1,2,4$\ast$]{Zheng Chen}
\author[1,8]{Jimeng Sun}

\affil[1]{Keiji AI Inc., USA}
\affil[2]{Keiji AI Japan K.K., Japan}
\affil[3]{Tianjin University, China}
\affil[4]{The University of Osaka, Japan}
\affil[5]{Great Bay University, China}
\affil[6]{The University of Hong Kong, China}
\affil[7]{Meta, USA}
\affil[8]{University of Illinois Urbana-Champaign, USA}

\affil[$\ast$]{Corresponding author: \href{mailto:chenz@sanken.osaka-u.ac.jp}{chenz@sanken.osaka-u.ac.jp}}

\date{}

\begin{document}

\maketitle

\setstretch{1.38}
\begin{abstract}
Language models and coding agents increasingly generate R code for biomedical analyses, but reliable results require more than code that runs. Existing benchmarks rarely compare outputs with reference results or distinguish execution failures from silent errors that produce plausible but incorrect results.
We introduce \method, a benchmark of 296 Bioconductor and Pharmaverse tasks with hidden reference outputs and diagnostic tools that separate interface errors, which prevent code from running, from silent errors. Evaluated directly across all tasks, the best-performing model passes 55.4\%; most clinical-task crashes stem from nonexistent functions or arguments. Agents that execute and revise code achieve pass rates of up to 82.4\%, primarily by correcting interface errors, yet 25\% of their error-free runs still generate incorrect outputs. These findings suggest that execution feedback helps agents learn how to use scientific software more than what analyses to perform. \method\ offers a benchmark and a verifier for self-correcting scientific agents.
\end{abstract}

\newpage
\section{Introduction}
\label{sec:introduction}

Artificial intelligence is changing how science is done, from generating hypotheses to running experiments~\citep{wang2023scientificdiscovery}.
In biomedicine, agents built on language models now plan and carry out data analyses~\citep{gao2024empowering,huang2025biomni,swanson2025virtuallab}, and many researchers already use such models to write code~\citep{vannoorden2023aiscience}.
In biomedical research, R is the de facto standard programming language, with applications spanning omics data analysis \cite{2025mlomics}, drug development pipelines \cite{rfordrugdiscovery}, and clinical regulatory reporting \cite{rforclinical}.
This is because R was built specifically for statistical computing, with native support for tabular and vectorized data structures that naturally reflect the characteristics of molecular and clinical data.
Recognizing its central role in the field, the FDA formally accepted R-based file formats in electronic regulatory submissions in September 2025 \citep{rconsortium2025ectd}.
The reliability of this computational foundation is therefore critical to the credibility of biomedical findings and the decisions they inform. Errors in analysis code can propagate into scientific conclusions while leaving outputs that appear plausible. For example, a single software error led to five retractions~\citep{miller2006nightmare}, while silent gene-name conversions by spreadsheet software affected about a fifth of papers publishing gene lists~\citep{ziemann2016genename}. As AI increasingly writes biomedical analyses, the key question is not whether it can generate R code, but whether the resulting analyses can be trusted~\citep{messeri2024illusions}.

In this work, we examine the boundaries of AI's ability to generate reliable R code for biomedical research.
Reliability requires more than executable code: an analysis must preserve the scientific meaning of the data and the validity of the operations applied to them. 
This rests on two foundations: knowledge of R’s ecosystem of specialized packages and knowledge of the biomedical principles that govern their use. Package knowledge includes knowing which functions are available, what arguments they require, and which data objects they accept.
Biomedical knowledge, in turn, is needed to ensure that the use of these packages is appropriate for the data and the scientific question. 
This includes understanding data-generating processes, statistical assumptions, and domain conventions that are often left implicit in code~\citep{Giorgi2022RLanguageBioinformatics}.
We focus on a distinction between interface errors, which trigger explicit execution errors, and silent errors, in which code executes successfully but produces incorrect results.
For example, clinical trial-day calculations exclude day 0; code that violates this convention can run without error while reporting incorrect study days.

Recently, a growing number of benchmarks have been proposed to evaluate coding capabilities and accelerate the development of coding agents~\cite{chen2021evaluating,austin2021program,lai2023ds,zhuo2025bigcodebench,tian2024scicode}.
However, most benchmarks focus on Python, and few evaluate R-based biomedical analyses against reference results. 
BioCoder evaluates bioinformatics-specific code generation~\cite{BioCoder} and BioDSBench studies biomedical data-science programming copilots~\cite{wang2026DSWizard}, but these evaluations rarely distinguish between interface errors and silent errors.
These limitations leave a gap in evaluating the reliability of AI-generated biomedical R code: execution success alone cannot establish whether an analysis is correct. 
A shared, executable testbed is needed to distinguish execution failures from silent errors and compare systems against domain-specific reference results.

\begin{figure*}[p]
  \centering
  \includegraphics[width=\textwidth]{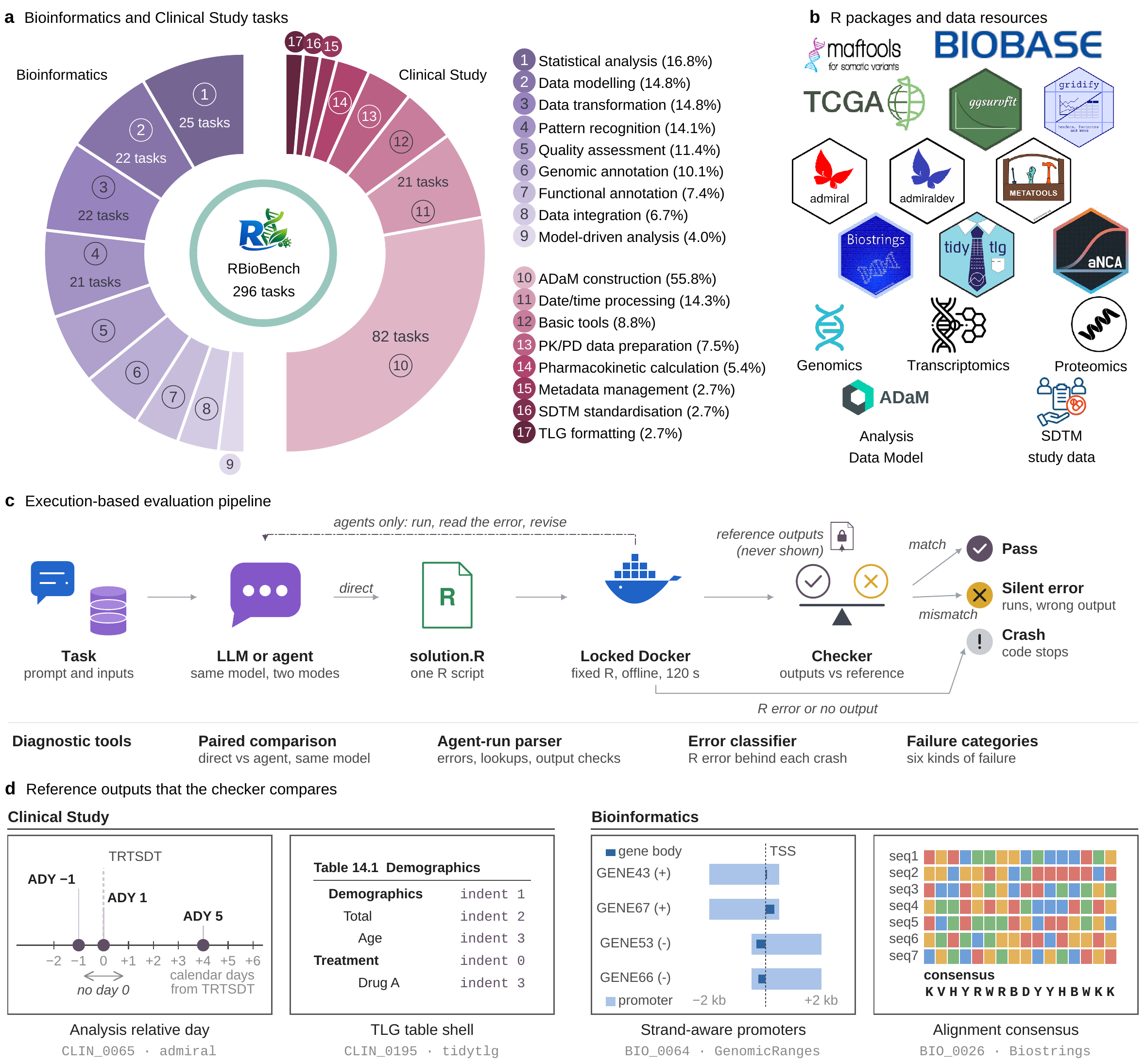}
  \caption{\textbf{Overview of \method.}
  \textbf{a}, Tasks per category on the Bioinformatics (149 tasks) and Clinical Study (147 tasks) tracks; numbers match the list on the right, with percentages within each track. ADaM and SDTM are CDISC standards for clinical datasets; TLG, tables, listings and graphs; PK/PD, pharmacokinetics and pharmacodynamics.
  \textbf{b}, Examples of the R packages, data resources and data types used.
  \textbf{c}, How an attempt is graded. The model or agent returns one R script; a locked Docker container runs it, and a checker compares its outputs with reference outputs that no model sees. Agents can also run the script and revise it before submitting (dashed loop at top). The bottom row lists the tools that explain each failure.
  \textbf{d}, Reference outputs of four tasks (task identifier and package under each panel): an analysis day count (ADY) from the treatment start date (TRTSDT) that skips day 0; the row indentation of a clinical table; the region just before each gene's start site (TSS), which depends on the direction in which the gene is read; and the most common letter at each position of lined-up sequences.}
  \label{fig:overview}
\end{figure*}

In this paper, we present \method, a benchmark of 296 biomedical R tasks with hidden reference outputs and diagnostic tools for pinpointing failures (Fig.~\ref{fig:overview}).
Each task consists of a natural-language instruction, structured input files and reference outputs that no model sees.
The generated R code runs in a locked Docker environment, and a checker compares its outputs with the reference outputs, so that new systems can be evaluated on the same tasks, inputs and grading.
The benchmark therefore measures whether a system meets the requirements of packages, data structures and output formats, not merely whether its code runs.
We assess 21 model settings, evaluating each model both directly and as part of an agent, a system that can run its code and revise it before submitting.
When prompted directly, current models fail primarily because they lack knowledge of the relevant packages.
Agents correct most interface errors but substantially fewer silent errors, meaning that code can run successfully and still produce incorrect results.
Execution feedback therefore helps agents learn how to use scientific software more than what analyses to perform.
By checking every output against a reference, \method\ can identify incorrect results that appear complete, providing useful feedback to agents and to the people who train them.

\section{Results}
\label{sec:results}

\makeatletter
\setlength{\@fptop}{0pt}
\makeatother
\renewcommand{\topfraction}{0.92}
\renewcommand{\textfraction}{0.06}
\renewcommand{\floatpagefraction}{0.6}
\setcounter{topnumber}{2}
\setcounter{totalnumber}{4}

\subsection{The benchmark}
\label{subsec:benchmark}

\method\ comprises two tracks (Fig.~\ref{fig:overview}a,b; Supplementary Fig.~\ref{fig:sample_tasks}).
The Bioinformatics track contains 149 tasks in nine categories, such as genomic annotation and quality assessment, and the Clinical Study track contains 147 tasks in eight categories, such as analysis-dataset construction and date processing.

Each task requires a single R script, \texttt{solution.R}, which is executed in a locked Docker container with fixed package versions, no internet access, and a 120-s time limit (Fig.~\ref{fig:overview}c).
An attempt is classified as a crash if the script stops with an R error or fails to write a required output.
Otherwise, a checker compares each output file with a hidden reference output; the attempt passes if all files match and is counted as a silent error if any file differs.
The reference outputs capture what an analyst would check (Fig.~\ref{fig:overview}d).

We assess 21 model settings, evaluating each model either directly or as part of an agent (Fig.~\ref{fig:performance_by_paradigm}a; Supplementary Notes~\ref{app:benchmark_construction}--\ref{app:evaluation}).
Seven direct LLMs generate the script in a single response without executing it; for Clinical Study, the prompt includes the first rows of each input file.
The remaining 14 settings are agents, which can execute their code, inspect the output, and revise the code before submitting.
Only the submitted script is graded.
We refer to each run of the code as an execution and to the complete attempt as an agent run.
Three agent settings are managed coding agents developed by model providers (Codex with GPT-5.6 or GPT-5.5, and Claude Code with Claude Sonnet 4.6), six use the minimal open-source mini-SWE-agent with different models, and five are open-source agent frameworks, such as Biomni, all running Qwen3-Coder-480B.

Performance is reported as Pass@1, the proportion of tasks passed in a single attempt.
Direct LLMs and the agent frameworks made three attempts per task; for these settings, Pass@1 is the mean across attempts, and Pass@3 is the proportion of tasks passed at least once.
Diagnostic tools then characterize each failure.
An error classifier identifies the R error underlying each crash, with errors arising from package misuse classified as interface errors, and predefined rules assign each failed task to one or more of six failure categories.

\subsection{Current language models lack knowledge of biomedical R packages}
\label{subsec:main_results}

\begin{figure*}[tbp]
  \centering
  \includegraphics[width=\textwidth]{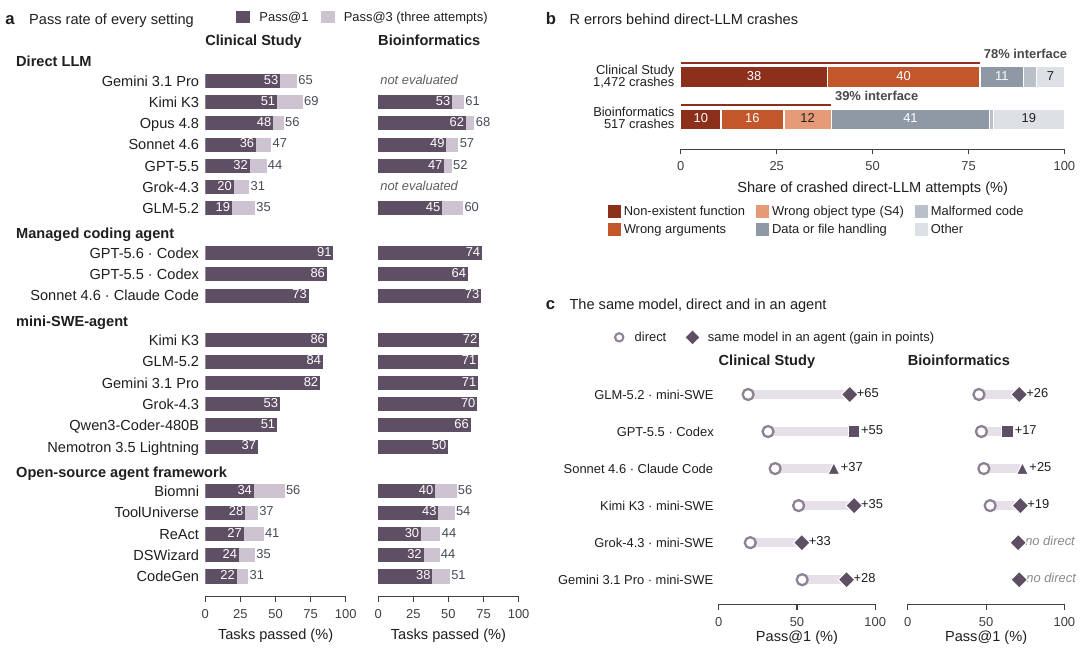}
  \caption{\textbf{In a single attempt, no direct LLM passes more than 53.3\% of Clinical Study or 62.4\% of Bioinformatics tasks, whereas the best agents achieve higher pass rates, particularly on Clinical Study.}
  \textbf{a}, Pass@1 of every setting on each track (dark bars and values). For settings with three attempts per task, the light extension shows Pass@3. Rows are grouped by kind of setting and sorted by Clinical Study Pass@1. Labels use short names, for example Opus 4.8 for Claude Opus 4.8 and mini-SWE for mini-SWE-agent.
  \textbf{b}, The R error behind each crash of a direct LLM, pooled over models. The three red-orange classes are interface errors; grey classes are other errors. Errors from loading a missing package are counted with non-existent functions. An S4 error means that the code gave a function the wrong type of Bioconductor data object.
  \textbf{c}, The same model prompted directly (open circles) and inside an agent (diamonds, mini-SWE-agent; squares, Codex; triangles, Claude Code), with the gain in percentage points.}
  \label{fig:performance_by_paradigm}
\end{figure*}

When prompted directly, no model passes more than 53.3\% of Clinical Study tasks (Gemini 3.1 Pro) or 62.4\% of Bioinformatics tasks (Claude Opus 4.8) in a single attempt (Fig.~\ref{fig:performance_by_paradigm}a).
Across all 296 tasks, Claude Opus 4.8 achieves the highest Pass@1 among the direct LLMs evaluated on both tracks, at 55.4\%.
Additional attempts help only partially: the best direct Pass@3 on Clinical Study is 69.4\% (Kimi K3), whereas the best agent reaches 91.2\% with a single attempt.

These failures stem from limited knowledge of the packages rather than of the R language itself.
Syntax errors account for at most 5.4\% of each model's attempts.
By contrast, 47.7\% of direct Clinical Study attempts crash, and 78\% of these crashes are interface errors (Fig.~\ref{fig:performance_by_paradigm}b; Methods), in which the code passes an argument that the function does not accept or calls a nonexistent function, such as \texttt{derive\_vars\_\allowbreak merged\_\allowbreak exist\_flag()}.

\subsection{Agents improve pass rates, particularly on Clinical Study}
\label{subsec:llm_vs_agents}

\begin{figure*}[tbp]
  \centering
  \includegraphics[width=\textwidth]{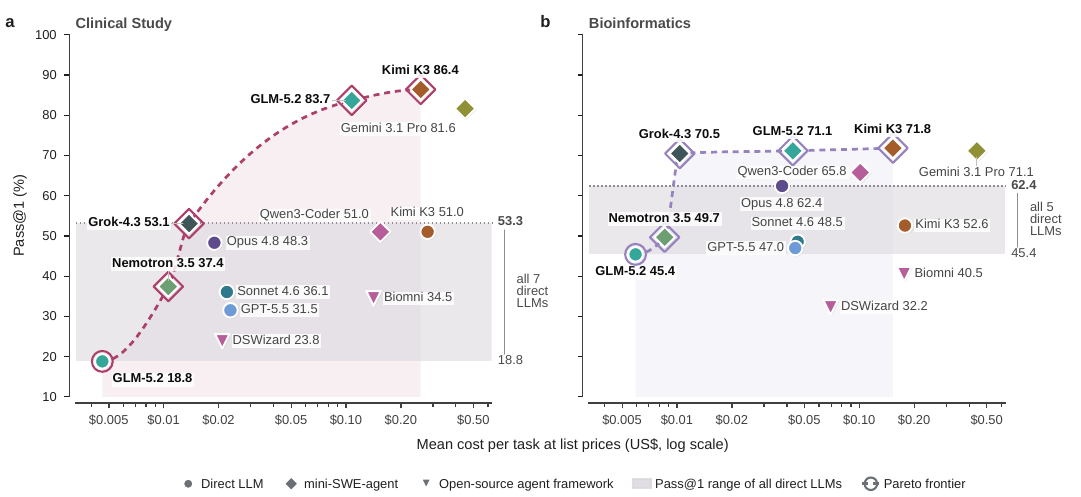}
  \caption{\textbf{Beyond a few cents per task, additional spending on a direct LLM yields little improvement, whereas the best mini-SWE-agent settings pass substantially more tasks at a similar cost, particularly on Clinical Study.}
  Pass@1 against mean cost per task, at the providers' list prices, on Clinical Study (\textbf{a}) and Bioinformatics (\textbf{b}), for direct LLMs and open-source agents with cost data (Methods). Managed coding agents are not shown because their tools are billed by subscription and one recorded only total tokens, so their costs are less comparable; they are listed in the source data. Marker shape gives the kind of setting and color the model. The grey band spans the Pass@1 of all direct LLMs on the track, including those without cost data, and the dotted line marks the best of them. Point labels name the model or framework. Ringed points with bold labels are on the Pareto frontier: no other point both costs less and passes more. The dashed curve links them; the light shading below it, in the track color, holds results that some frontier point matches or beats at equal or lower cost.}
  \label{fig:cost}
\end{figure*}

Executing code substantially improves the performance of the same model (Fig.~\ref{fig:performance_by_paradigm}c).
For example, GLM-5.2 passes 18.8\% of Clinical Study tasks when prompted directly but 83.7\% within mini-SWE-agent.
Across the models evaluated in both modes, the gain ranges from 28 to 65 percentage points on Clinical Study and from 17 to 26 points on Bioinformatics.
Codex with GPT-5.6 achieves the highest overall Pass@1, 82.4\% (95\% confidence interval (CI) 77.7--86.3), yet no setting exceeds 73.8\% on Bioinformatics.
Fifteen tasks, 12 of them in Bioinformatics, are solved by no setting, although each reference solution passes (Supplementary Table~\ref{tab:unsolved}).
Agent design also matters.
With the same model, mini-SWE-agent passes 51.0\% of Clinical Study tasks, compared with 22.2--34.5\% for the five frameworks, which also sampled at a higher temperature (Methods).

Cost shows a similar pattern (Fig.~\ref{fig:cost}; costs estimated from token usage at list prices, Methods).
Beyond a few cents per task, additional spending on a direct LLM yields little improvement.
Kimi K3 at maximum reasoning costs 15 times as much per Clinical Study task as Claude Opus 4.8 for a gain of only 2.7 points.
By contrast, the same budget yields much larger gains within an agent: Kimi K3 costs about the same with and without mini-SWE-agent but passes 35 points more Clinical Study tasks within it.

\subsection{Silent errors remain difficult for agents to correct}
\label{subsec:failures}

\begin{figure*}[tbp]
  \centering
  \includegraphics[width=\textwidth]{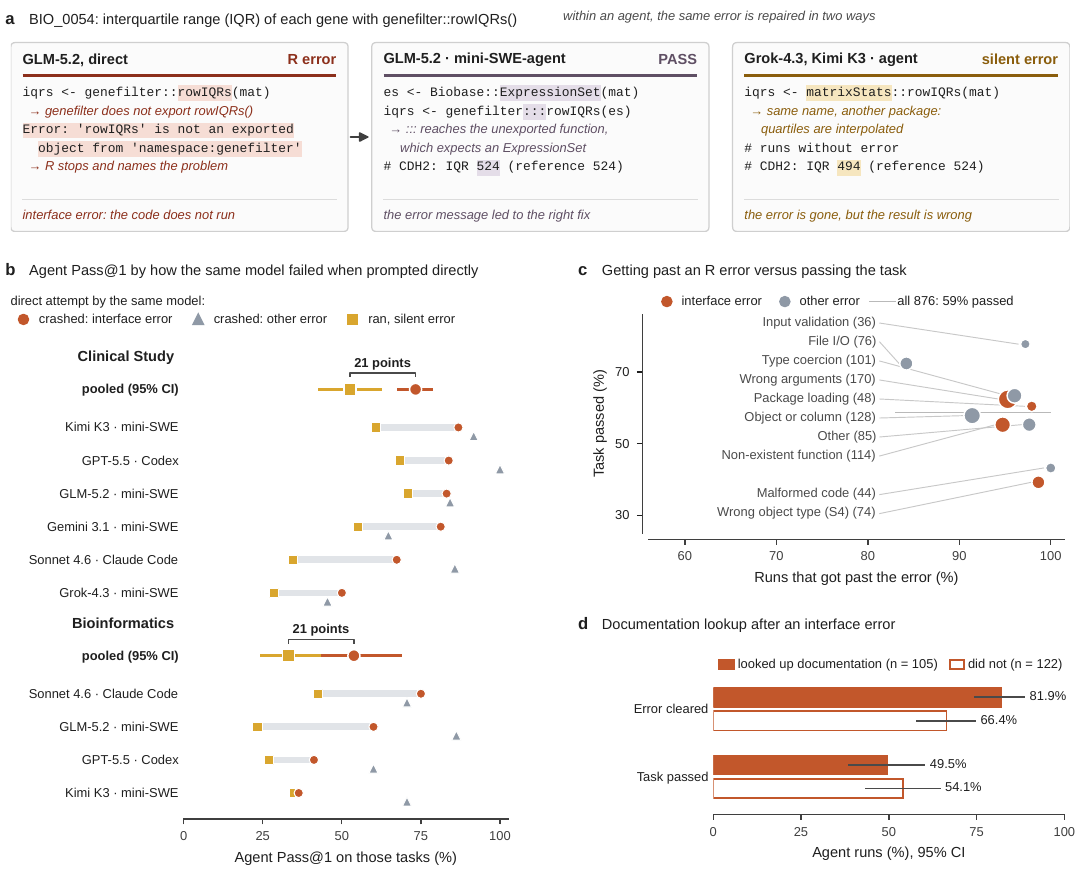}
  \caption{\textbf{Agents correct interface errors, which R reports, more often than silent errors.}
  \textbf{a}, Task BIO\_0054, in which a single interface error leads to both outcomes. Prompted directly, GLM-5.2 calls \texttt{genefilter::rowIQRs()}, which the package does not export, and R stops with an error. Within mini-SWE-agent, GLM-5.2 locates the function and passes, whereas Grok-4.3 and Kimi K3 substitute the identically named \texttt{matrixStats::rowIQRs()}; their code runs but returns an interquartile range of 494 instead of 524 for the gene CDH2, a silent error (Fig.~\ref{fig:silent}a). Code is abridged from the saved scripts; shading marks the code behind each outcome, and italic notes explain it.
  \textbf{b}, Agent Pass@1 on tasks where the same model's first direct attempt crashed with an interface error (circles), crashed with another error (triangles) or gave a silent error (squares). Each row is one agent setting whose model was also tested directly; bold rows combine the settings on each track, with 95\% CIs, and the bracket gives the difference between the two pooled rates.
  \textbf{c}, Agent runs grouped by the first R error in any R code the agent ran (red-orange, interface errors: non-existent function, wrong arguments, package loading and wrong object type; grey, other errors): the share of runs that got past the error (a later execution ran without error), and the share that passed. The classes are finer than in Fig.~\ref{fig:performance_by_paradigm}b because they include errors that agents met while working. Marker area gives the number of runs; the line marks the pass rate of all 876 runs with an error.
  \textbf{d}, Agent runs whose submitted script first stopped with an interface error, grouped by whether the agent then looked up documentation (help pages, argument lists, exported functions or function source): the share in which a later execution ran without error, and the share that passed, with 95\% CIs. The comparison is observational.}
  \label{fig:interface}
\end{figure*}

Agents can correct errors that R reports, but R reports crashes, not silent errors.
Within agents, crashes become rare: for the four models evaluated in both modes on both tracks, the crash rate on Clinical Study falls from 31.7--66.4\% of direct attempts to at most 2.0\%.
Silent errors, however, persist at 13--25\% of Clinical Study attempts with or without an agent, and on Bioinformatics they become the most common failure type among agents.

Task BIO\_0054 shows both types of error in a single task (Fig.~\ref{fig:interface}a; Supplementary Note~\ref{app:case_studies}).
The task requires the interquartile range of each gene's expression computed with \texttt{genefilter::rowIQRs}, which yields 524 for the gene CDH2.
Because the package does not export this function, a standard call fails with an interface error.
Some agents located the function and passed.
Others instead used the identically named \texttt{matrixStats::rowIQRs}, which computes quartiles slightly differently; their scripts ran without error but returned 494.

To test whether the type of error matters, we grouped tasks by how the model failed when prompted directly and measured how often the corresponding agent then passed each group (Fig.~\ref{fig:interface}b; Supplementary Table~\ref{tab:repair}).
When the direct attempt crashed with an interface error, the agent passed 73.3\% of Clinical Study tasks; when it produced a silent error, the agent passed only 52.6\%, a difference of 20.7 percentage points.
The difference is identical on Bioinformatics (53.8\% versus 33.1\%), exceeds chance on both tracks (Supplementary Table~\ref{tab:bootstrap}), and appears, at 1 to 37 points, in every agent setting whose model was also evaluated directly.

Resolving an R error does not ensure a correct result.
We parsed the logs of 2,072 agent runs, one per task for the six mini-SWE-agent settings and Codex with GPT-5.6 (Methods).
In 876 of these runs, at least one execution stopped with an R error.
Although a later execution ran without error in 95\% of these runs, only 59\% passed (Fig.~\ref{fig:interface}c).
Additional effort did not close this gap.
After an interface error in the submitted script, agents that consulted documentation resolved the error more often (81.9\% versus 66.4\%) but did not pass more often (49.5\% versus 54.1\%; Fig.~\ref{fig:interface}d).
Runs that reached mini-SWE-agent's limit of 30 actions passed less often than those completed within five (33.1\% versus 79.7\%), in part because harder tasks require more actions.

Of the six failure categories, two shift most between direct LLMs and agents (Supplementary Fig.~\ref{fig:taxonomy_heatmap}a; Supplementary Note~\ref{app:failure_taxonomy}).
On Clinical Study, the share of failure labels for code that does not run falls from 52\% to 26\%, and incorrect final results become the largest category.
On Bioinformatics, the share for data in the wrong form rises from 30\% to 53\%.

\subsection{Error-free execution does not guarantee correct results}
\label{subsec:selfcorrection}

\begin{figure*}[tbp]
  \centering
  \includegraphics[width=\textwidth]{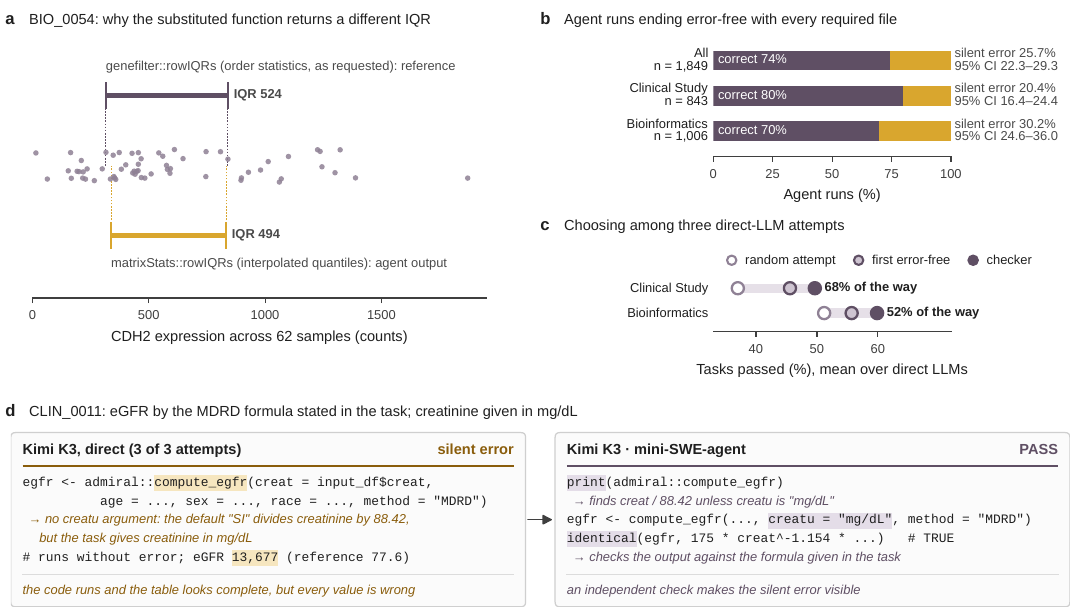}
  \caption{\textbf{Error-free execution does not guarantee correct results, and silent errors become visible only against an independent check.}
  \textbf{a}, Task BIO\_0054 (Fig.~\ref{fig:interface}a): expression of the gene CDH2 in the task's 62 samples, with the interquartile range that the task asks for (reference) and the one that agents returned after substituting a function of the same name.
  \textbf{b}, Agent runs that ended with an error-free execution and wrote every required file: the share correct and the share with a silent error, with 95\% CIs.
  \textbf{c}, Direct-LLM pass rate when one of three attempts is chosen at random, as the first that ran without error, or by the checker. Percentages show how much of the gap between random picking and the checker the first error-free choice closes.
  \textbf{d}, Task CLIN\_0011. This is the only case we examined in which an agent clearly identified a silent error on its own. The task gives creatinine in mg/dL and states the MDRD formula; \texttt{admiral::compute\_egfr()} assumes SI units by default and divides creatinine by 88.42. Prompted directly, Kimi K3 used the default in all three attempts: the code ran, but the estimated glomerular filtration rate (eGFR) for a patient with creatinine 0.8 mg/dL was 13,677 instead of 77.6. Within mini-SWE-agent, the same model printed the function body, set the unit and confirmed that its output was identical to the stated formula. Code is abridged as in Fig.~\ref{fig:interface}a.}
  \label{fig:silent}
\end{figure*}

To the agents, silent errors appeared to be successes.
In 96.9\% of agent runs that ended in a silent error, the last execution before submission produced no R error, and in 84.9\% the agent had inspected its output files.
Conversely, 25.7\% of the 1,849 agent runs that ended without error and wrote every required file were incorrect (Fig.~\ref{fig:silent}b).
In BIO\_0054, for example, the substituted function ran without error, yet its quartiles differ from those the task requires (Fig.~\ref{fig:silent}a).

Error-free execution is also an unreliable criterion for selecting among a direct LLM's three attempts (Fig.~\ref{fig:silent}c; Supplementary Table~\ref{tab:verifier}).
The checker, which has access to the reference outputs, acts as an ideal selector: it submits a passing attempt whenever one exists, so its pass rate equals Pass@3.
Selecting the first attempt that ran without error recovers 68\% of the benefit of ideal selection on Clinical Study, where most failures are crashes, but only 52\% on Bioinformatics, where more failures are silent.

A silent error becomes visible when the agent can compare its output with an independent check.
In CLIN\_0011, \texttt{admiral::compute\_egfr()} silently assumes SI units, whereas the task gives creatinine in mg/dL (Fig.~\ref{fig:silent}d).
Prompted directly, Kimi K3 accepted the default and reported implausible values.
Within mini-SWE-agent, the same model read the function's code, set the unit and confirmed that its output matched the formula stated in the task.

\section{Discussion}
\label{sec:discussion}

Current language models lack knowledge of biomedical R packages, and execution feedback supplies only part of what they need.
When prompted directly, even the best-performing models pass roughly half to three fifths of the tasks, often because they call nonexistent functions.
Within an agent, they correct most of these errors, because a misused package produces an error message.
By contrast, they correct far fewer silent errors, because an incorrect result appears plausible and may violate a convention that the software never states.
Without external feedback, models are known to correct themselves poorly~\citep{huang2024cannot}.
Our analyses and four case studies (Supplementary Note~\ref{app:case_studies}; Supplementary Table~\ref{tab:cases}) suggest four properties of self-correction in scientific programming.

\subsection*{Four properties of self-correction in scientific programming}

\emph{1. Agents learn what the execution environment reveals.}
When an error message identifies a missing function or an invalid argument, agents find the correct call, often in the installed package itself, and produce code that runs.
As a result, they pass most Clinical Study tasks on which the same model, prompted directly, crashed with an interface error (Fig.~\ref{fig:interface}b,c).
A self-improving agent could retain this knowledge, for example as notes on package functions; however, such notes would make code run, not make it correct.

\emph{2. Error-free execution does not imply a correct result.}
Approximately one in four agent runs that end without error and write every required file remains incorrect, and selecting attempts by error-free execution recovers only part of the benefit of selection by the checker (Fig.~\ref{fig:silent}b,c).
A self-improving agent that treated such runs as successes would therefore learn from an incorrect program about one time in four.

\emph{3. Additional effort cannot replace a check of correctness.}
Neither documentation lookups nor longer agent runs were associated with higher pass rates.
Additional computation and attempts are most effective when a test or another check indicates whether the answer is correct~\citep{zhu2025scalingtesttimeagents,wan2026deepverifier}.
Without such a signal, the agent spends its effort on the errors it can observe.

\emph{4. Silent errors become visible only against an independent check.}
Agents did pass some tasks on which the direct attempt produced a silent error (Fig.~\ref{fig:interface}b), but we cannot determine whether they detected the error or simply wrote different code.
Among the cases we examined, only one agent clearly identified a silent error on its own.
In CLIN\_0011, the task gives creatinine in mg/dL, whereas \texttt{admiral::compute\_egfr()} assumes SI units by default.
The agent detected the mismatch by checking its output against a formula given in the task (Fig.~\ref{fig:silent}d).
Although this evidence rests on a single case, the remedy is general: a formula, a known value, a unit check, or a test with a known answer can make a silent error visible.

\subsection*{Implications for building and evaluating scientific agents}
Reliable scientific agents will depend as much on the checks available to them as on the models they use.
Checks such as comparisons with reference outputs, unit checks, and domain-specific tests make silent errors visible, and could be used to evaluate self-improving agents, to reward them during training, or to select their best attempts.
Because such checks require reference outputs, they are better suited to training and evaluation than to routine use, and held-out tasks are needed to prevent agents from optimizing for the checks rather than for the task.
In addition, fields should make their conventions explicit: step-by-step workflows that state rules and checks, as some clinical pipelines already do~\citep{wang2025trialmind}, may help where agents cannot infer a rule on their own.

This study has several limitations.
\method\ covers selected Bioconductor and Pharmaverse packages at fixed versions.
Models may have encountered similar code during training, although newly created input data and the grading of outputs rather than code reduce this risk.
The Clinical Study tasks do not assess practices required by regulators, such as independent double programming, so passing them does not indicate readiness for regulatory work.
Agents also work with the input files rather than a preview and can take many steps, so part of their improvement may stem from these differences rather than from code execution alone (Methods).
The agent-run analyses cover seven settings, detect events by text matching, and report associations that are not adjusted for task difficulty.
Finally, our data cannot separate silent errors caused by missing domain knowledge from those caused by tasks that leave a convention unstated. We hypothesize that unstated domain conventions, more than coding ability, limit current agents, and we will continue to update \method\ and its testbed to test this hypothesis.

\section*{Methods}
\label{sec:methods}

\subsection*{Benchmark design}

\method\ is designed as a reusable execution-based resource for biomedical R code generation in two package ecosystems.
The Bioinformatics track contains 149 tasks grounded mainly in Bioconductor workflows, along with a few CRAN packages commonly used alongside them (for example, Seurat, ape, and survival), including omics data processing, genomic intervals, sequence analysis, mutation summaries, network analysis, and related structured outputs.
The Clinical Study track contains 147 tasks grounded in Pharmaverse/CDISC-style workflows, including ADaM derivation, SDTM conversion, date and datetime processing, pharmacokinetic summaries and table/listing/figure generation.
Each task includes a natural-language instruction, structured input files, reference outputs, and an executable evaluator, enabling future systems to be tested against the same scientific programming contract.
The final denominator used for each reported result is recorded in the corresponding result source data. Every reported row is graded on the full task set of its track (149 Bioinformatics or 147 Clinical Study tasks); Gemini 3.1 Pro and Grok-4.3 were evaluated as direct LLMs on Clinical Study only.

\subsection*{Generation settings and evaluated systems}

We evaluated four system families: direct LLMs, managed coding agents, a public
mini-SWE-agent and open-source agent frameworks.
Direct-LLM rows contain three separately archived candidate records per task and
are summarized by Pass@1 (mean over the three records) and Pass@3; a record contains either an R program or an explicit
generation failure. Each generation request contained the benchmark
instruction, required relative input and output paths and, for the Clinical
Study “simple plus inputs” condition, a text preview of the task inputs. Managed
coding agents received the instruction and an input-only task workspace, could
inspect files and run local R commands, and had to leave one final
\texttt{solution.R}; these rows were evaluated at Pass@1. The managed
coding-agent rows are Claude Code~\citep{anthropic2025claudecode} with Claude Sonnet 4.6, and the Codex CLI~\citep{openai2025codexcli} with GPT-5.5
and with GPT-5.6, a later run at medium reasoning effort in
ephemeral (non-persistent) sessions. The archived Claude Code records of June 2026 list versions 2.1.156--2.1.159; the GPT-5.6 runs used Codex CLI 0.144.5, and the Codex CLI version of the GPT-5.5 runs was not recorded. All settings received the released task
prompts, which for Clinical Study include input previews.
The public mini-SWE-agent~\citep{yangswe} rows likewise used one input-only workspace per task, temperature
0 and a 30-step budget, and were evaluated at Pass@1. For Nemotron 3.5
Lightning, which lacks native tool calls, mini-SWE-agent passed one fenced Bash action per turn. The open-source agent
framework rows ran Biomni~\citep{huang2025biomni},
CodeGen, DSWizard~\citep{wang2026DSWizard},
ReAct~\citep{yao2023react} and ToolUniverse~\citep{gao2025tooluni_1}, all
driven by the same locally served Qwen3-Coder-480B model (the row labeled CodeGen is a single-call baseline with a fixed R-programming system prompt and does not use the CodeGen model), in two
modes:
three independent generations and a sequential three-round
execution-feedback loop. In the sequential mode, later rounds received status,
standard error and readable excerpts of the candidate outputs, but checker
details and reference outputs were removed from the feedback.
The archived summaries for the matched GPT-5.5 and Claude Sonnet 4.6 direct-LLM rows record that candidate 0 was reused from the corresponding Pass@1 run and candidates 1 and 2 were sampled at temperature 0.7.
Opus was re-evaluated from its saved programs without any new model call, because its archive does not preserve the complete request settings.
The Kimi K3 rows, direct and in mini-SWE-agent, used the model's maximum reasoning setting.
Supplementary Table~\ref{tab:generation_protocol} records the available protocol evidence.

In the archived Clinical Study runs of Codex with GPT-5.6 and of mini-SWE-agent, the agent workspace held placeholder input files with the expected column headers but synthetic values (and, for some tasks, different file names) rather than the graded input data, for 142--143 of 147 tasks; the prompt's input preview showed the fixture values. Grading always used the released fixture. Agents could therefore execute their code but had to rebuild representative inputs from the preview to test it, which several did.

\subsection*{Execution and grading}

Each available candidate was materialized as one \texttt{solution.R} file before
evaluation. For response-based generation, the release parser concatenates all
fenced R code blocks, falls back to unlabeled fenced blocks and otherwise uses
the full response; recovered historical rows used the already archived
\texttt{solution} field or saved R file rather than re-extracting a new answer.
The evaluator runs each candidate in a fresh Docker container using the pinned R
image. The task inputs and \texttt{solution.R} are mounted read-only, and only a
temporary output directory is writable. A host-side timeout terminates each
test case after 120 seconds. Containers run without network access
(\texttt{-{}-network none}); no explicit CPU or memory limits are set, so we do not
claim those controls.
For each task, the evaluator materializes the input directory, runs the candidate
program and compares every required artifact against the corresponding reference
output. CSV and TSV files must have the same shape and column-name set as the
reference, so additional or missing columns fail; columns are matched by value only
for the 30 output files flagged in the evaluator configuration as having column names the
prompt does not state (Supplementary Table~\ref{tab:comparator_spec}). Unless a task explicitly
requests strict ordering, column order and sortable row order are ignored. Numeric
cells are compared with relative tolerance $10^{-3}$ and absolute tolerance
$10^{-6}$, with missing-value locations required to agree, whereas non-numeric
cells are compared after trimming leading and trailing whitespace. RDS files are
read in R and follow either strict object comparison or a manifest-declared
structural checker. JSON, VCF, MAF, FASTA, FASTQ, Newick, GMT and plain-text
outputs are parsed and compared by content, ignoring serialization choices that
carry no information; remaining file types are compared byte for byte.
Output-name normalization is disabled
in the frozen paper evaluator. A task passes only if its program executes and all
required artifacts match for its test case (each task has one test case, a single set of input data). A missing candidate,
generation or agent error, timeout, non-zero R execution, absence of required
outputs, or any failed checker is retained as a non-pass, and failed samples are
not silently dropped from the denominator. For example, mini-SWE-agent runs that ended without a saved \texttt{solution.R} (Clinical Study: 19 for Gemini 3.1 Pro, 18 for Nemotron 3.5 Lightning, 6 for Qwen3-Coder-480B and 1 for GLM-5.2; Bioinformatics: 1 for Nemotron 3.5 Lightning) count as failures. For agents, ``no required output'' includes runs that ended without a saved solution or at the step limit. Supplementary
Table~\ref{tab:comparator_spec} gives the complete decision rules and examples.

\subsection*{Metrics and denominators}

Let $y_{ij}=1$ when candidate or run $j$ for task $i$ passes the frozen
evaluator and $0$ otherwise. For $N$ tasks, Pass@$k$ is
$\frac{1}{N}\sum_i \mathbf{1}\{\max_{1\leq j\leq k} y_{ij}=1\}$, where the $k$
candidates or runs are generated independently, and no sample receives another
sample's execution result. The main comparison metric is Pass@1. For systems run
once per task (managed coding agents and mini-SWE-agent), it is the fraction of
tasks whose single run passes; for systems with $k=3$ independent samples (direct
LLMs and the independent open-source-agent condition) it is the mean over samples,
$\frac{1}{N}\sum_i \frac{1}{k}\sum_{j=1}^{k} y_{ij}$, with Pass@3 reported alongside.
Because some direct-LLM settings reuse candidate 0 from an earlier Pass@1 run and
sample candidates 1--2 at temperature 0.7, the three samples are not identically
distributed; the reported Pass@1 is therefore the average of the archived samples, not an
unbiased estimate of a single-sample rate.

Feedback@3 denotes a different budget: one sequential agent run of at most
three generate--execute rounds for each task. Round $r>1$ is conditioned on the
sanitized execution status, standard error and readable candidate-output
excerpts from round $r-1$; the agent run stops at the first passing round or
after round 3. A task receives one Feedback@3 outcome indicating whether any
round in that dependent agent run passed. Thus Feedback@3 is neither three
independent samples nor interchangeable with Pass@3. The main-text
figures include the independent three-sample open-source-agent
condition and exclude Feedback@3. All task-level rates retain generation
failures and missing outputs as zeroes in the full denominator.

\paragraph{Selection among samples.} For each direct-LLM setting we compared
three rules for submitting one of a task's three archived samples: a random
sample, whose expected pass rate is Pass@1; first error-free selection, which
submits the first sample in sample order whose script ran and wrote the
required output (the checker then accepted or rejected it), or sample 0 if
none did; and checker (oracle) selection, which submits a passing sample if
one exists and so equals Pass@3. The share of the oracle's gain over random
selection that first error-free selection recovers is
$(\text{exec}-\text{Pass@1})/(\text{Pass@3}-\text{Pass@1})$, reported per
model and for the mean over models on each track (Supplementary
Table~\ref{tab:verifier}). Oracle selection uses the reference outputs and is
therefore an upper bound for evaluation, not a procedure available at
deployment.

\subsection*{Cost accounting}

Mean model cost per task is the API-equivalent cost of the model calls recorded
for one attempt (one sample) at a task, averaged over tasks with recorded cost.
The locally served Qwen3-Coder-480B was priced at Alibaba Cloud's international
list rates. Provider-reported costs
were used where logged; otherwise recorded token usage was repriced at the
providers' standard list prices (retrieved August 2026). For direct-LLM records
without usage metadata, prompt and response text were re-tokenized, and for one
managed-agent setting that logged only total tokens (Codex with GPT-5.5), an
80:20 input-to-output split was assumed; the recovered Claude Opus 4.8 costs are re-tokenized from the archived prompts and responses. Costs exclude infrastructure, operator time and subscription fees.
Fig.~\ref{fig:cost} shows the mean cost per task of direct LLMs and open-source agents separately for each track; ReAct, ToolUniverse and CodeGen and the direct runs of Gemini 3.1 Pro and Grok-4.3 have no cost record. Per-track costs of all settings are given in the source data.

\subsection*{Failure categories}

We analyzed non-passing tasks with a non-exclusive set of failure categories derived from execution traces, generated programs, and output-comparison reports.
The categories follow prior work that classified bioinformatics-agent failures from execution logs \citep{liu2026singlecellagents,liu2025genotex,BioCoder}, studies of production-genomics workflow failures \citep{ahmed2021workflow} and requirements for reproducible bioinformatics analysis \citep{khan2019cwlprov,caliskan2023metadata,gruning2018reproducibility}.

Guided by these precedents and restricted to evidence observable under the
frozen evaluator, we used six categories: (1) \emph{input data and artifacts},
covering absent, unreadable or incorrectly addressed inputs and required
outputs; (2) \emph{metadata, identifiers and annotation}, including gene or
sample identifiers, labels, species, groups and column semantics; (3) \emph{data
structure and interoperability}, including incompatible matrices, tables,
indices, serialized objects and Bioconductor/Pharmaverse structures; (4)
\emph{quantitative and statistical validity}, covering numerical disagreement,
missing-value discordance and tolerance failures; (5) \emph{biological result
and output validity}, covering incorrect labels, classes, result content and
other domain-facing outputs; and (6) \emph{execution and environment}, covering
syntax, dependency, API, timeout, resource and other code-engineering failures.
We did not infer an unobserved workflow or parameter-selection cause solely from
an incorrect final output. Labels were assigned by deterministic rules over the
evaluator's recorded diagnostics (execution status, standard error, checker
tier and mismatch type); no language model was used for labeling, and the
release provides the rules and the evidence fields behind every label.

Attempts were first aggregated by task under each experiment's reported operating
mode. A Pass@3 task was excluded from failure analysis if any of its three
independent attempts passed, whereas a Pass@1 task was represented by its single
attempt. For a task that remains failed, category labels are the union of labels
supported across its archived attempts. A failed task may receive more than one label because an
upstream error can propagate across workflow stages. For system $s$ and category
$c$, we report the proportion of all evaluated tasks for that system in which
category $c$ is present, $n_{s,c}/n_{s,\mathrm{all}}$. Category percentages therefore need not sum to 100\% because
categories are non-exclusive. Missing saved solutions remained in the all-task
denominator but received only labels supported by the archived evidence; tasks
without sufficient diagnostic evidence were not assigned speculative
domain-specific labels.
The failure-category panels (Supplementary Fig.~\ref{fig:taxonomy_heatmap})
use a fixed set of eight representative settings covering every system family:
two direct LLMs (Kimi K3 and Claude Opus 4.8), two managed coding agents
(Claude Code with Claude Sonnet 4.6 and Codex with GPT-5.6), one open-source agent framework
(Biomni) and three mini-SWE-agent settings (Kimi K3, GLM-5.2 and Grok-4.3); the
per-setting label counts for all evaluated settings are provided in the
supplementary source data.
The eight settings were fixed with the error-analysis source data, before the panels were drawn, to cover every system family and to include one model, Kimi K3, both directly and in an agent; for Codex, the later GPT-5.6 run was chosen because its agent runs are also analyzed in Figs~\ref{fig:interface} and \ref{fig:silent}.

\paragraph{Observable and silent failures.}
Independently of the failure categories, every attempt was assigned one outcome: passed; silent error (the script completed and the checker rejected an output); or crashed (the script terminated with an error or did not write the required output).
For crashed attempts, we extracted the root R error message from standard error (the last \texttt{!} bullet of an rlang/cli condition, otherwise the message of the first \texttt{Error} line) and classified it by ordered regular-expression rules into malformed code; package not available; non-existent or unexported function; S4 class, slot or method dispatch; wrong arguments or argument types, including argument-validation errors in which a package rejects the type or allowed values of a named argument; and data, column or file handling; messages matching no rule were labeled other.
The four classes from package not available to wrong arguments form the \emph{interface} layer: failures to use a package's published API. Figure~\ref{fig:performance_by_paradigm}b merges package not available (3 Clinical Study crashes, none on Bioinformatics) with non-existent functions, so its three orange classes contain the four interface classes, and Fig.~\ref{fig:interface}b uses the same definition.
The rules and the extracted message of every crashed attempt are released with the source data.
For the task-level transition analysis (Fig.~\ref{fig:interface}b; Supplementary Table~\ref{tab:repair}), each model evaluated both directly and inside an agent contributes one pair per task: the outcome of its first direct sample (sample 0, the single-attempt view) and the outcome of the agent run. The agent pass rate is then reported separately for tasks whose direct attempt passed, crashed with an interface error, crashed otherwise or ran but gave a silent error. These are descriptive conditional rates; they do not identify which component of the agent produced a repair.
Agent runs of the six mini-SWE-agent settings and of Codex with GPT-5.6 (2,072 setting--task pairs) were parsed for R executions, error messages, documentation lookups (\texttt{help()}, \texttt{?}, \texttt{args()}, \texttt{formals()}, export listings, S4 introspection, printing function bodies or package source) and reads of the output directory after the first run of the solution script. Errors were detected lexically, so errors suppressed by the agent are under-counted; reading an output is counted as inspection whether or not it was compared with an expectation. An error counts as resolved by the agent when a later R execution in the same agent run ran without error. Error classes were assigned to the first error message of the agent run by deterministic rules analogous to those used for direct-LLM crashes but with a finer split (Fig.~\ref{fig:interface}c): non-existent function, wrong arguments, S4 class or dispatch and package loading are the interface classes, as above, whereas input-validation errors that a package raises about the content of its input data (for example units, required variables or value formats) and base-R type-coercion errors are reported as separate classes and counted among other errors; the direct-LLM classifier has no separate class for these and assigns them by their message. In the documentation-lookup analysis, an interface error in the solution script means a non-existent function, wrong arguments or an S4 dispatch error. A silent-error agent run is counted as having read its output when the agent read the content of a file in the output directory (not only listed it) after the first run of its solution script; 417 of 491 both ended with an error-free R execution and read their output, and 425 of 491 read it at all. These features are associations and do not control for task difficulty.

\subsection*{Statistical analysis}

Pass rates of settings run once per task are reported with two-sided 95\% Wilson score
confidence intervals; for three-sample settings, the averaged Pass@1 is reported as a point estimate. Wilson intervals retain nominal coverage at the sample sizes and
extreme proportions encountered here. The machine-readable source data report
these intervals for every promoted experiment row. For the single protocol-matched
paired comparison of Claude Code with Claude Sonnet 4.6 and Codex with GPT-5.5 under the
matched Clinical Study coding-agent protocol, outcomes were paired at the task
level. This comparison was not preregistered.
We used an exact McNemar test, computed as a two-sided binomial test on the
discordant pairs, and report both discordant counts. Heterogeneous
cross-paradigm or unmatched-prompt contrasts are descriptive rather than
inferential. We note that overlapping marginal confidence
intervals do not imply the absence of a paired difference, since task difficulty
is shared across systems and cancels in the paired contrast. All
confidence intervals are two-sided at the 95\% level. All interval and paired-test
inputs are rebuilt from the frozen task-level records without new model calls or
new grading.
For the transition and agent-run analyses (Figs~\ref{fig:interface} and \ref{fig:silent}), in which the same task contributes several correlated records (one per model or setting), we report task-cluster bootstrap intervals: tasks were resampled with replacement within each track, all records of a resampled task entered together, rates and differences were recomputed and the 2.5th and 97.5th percentiles of 2,000 replicates (fixed seed) formed the 95\% interval (Supplementary Table~\ref{tab:bootstrap}). Differences whose interval spans zero are described as showing no detectable association.

\subsection*{Data availability}

The benchmark tasks, prompts and input data, together with complete result packages (generated programs and task-level results) for selected models, are available on Hugging Face (\url{https://huggingface.co/datasets/xihaopark/RBioBench}).
As for the test set of GAIA~\citep{mialon2023gaia}, the reference outputs are withheld so that they do not enter model training data and cannot be optimized against directly; the authors will grade submitted outputs against them on request.
The reference outputs, the remaining generated programs and task-level results, failure labels, parsed agent-run features, per-figure source data and a table of model versions and run dates are available to editors and reviewers on request.

\subsection*{Code availability}

The evaluator runs in a pinned runtime image that is publicly available as \texttt{docker.io/xihaopark/r\_code} (digest \texttt{sha256:599df2c5\ldots}).
The evaluator source code, the Dockerfile and the analysis tools (R error classifier, failure-category labeling and agent-run parser) are available to editors and reviewers on request.

\subsection*{Use of large language models}

This work studies large language models and coding agents.
LLM-based coding assistants were used for code inspection, analysis scripting
and language editing; all outputs were checked by the authors, who take
responsibility for the scientific claims, analyses and manuscript content.

\section*{Author contributions}
X.P. conceived and designed the study, built the benchmark (task curation, reference solutions and evaluator), ran all experiments, performed the analyses and wrote the manuscript.
Z.C. and J.S. contributed to reviewing and writing the manuscript.
D.W., Z.Y., Z.H., Z.T., Y.Z., E.S., J.L., L.Z. and J.C. contributed to data collection, manual review of the benchmark tasks and checking of the experimental results, and provided feedback on the study.
All authors reviewed and approved the manuscript.

\section*{Competing interests}
X.P., Z.Y., E.S., Z.C. and J.S. hold positions at Keiji AI (Keiji AI Inc., USA, and Keiji AI Japan K.K., Japan), and J.S. is its chief executive officer. Keiji AI develops TrialMind, a platform of AI agents for clinical research, including literature review, trial design, biostatistics and real-world evidence.
\method\ evaluates general-purpose language models and agents and does not evaluate any Keiji AI product; the Discussion cites prior work on TrialMind by J.S.~\citep{wang2025trialmind} as an example of a clinical pipeline.
DSWizard, one of the open-source agent frameworks evaluated in this study, was
developed in prior work whose authors include Z.Y., Z.C. and J.S.\
\citep{wang2026DSWizard}; it was evaluated with the same backbone model, task
prompts, execution environment and evaluator as the other open-source frameworks.
The remaining authors declare no competing interests.

\bibliographystyle{unsrtnat}
\bibliography{reference}

\begin{thebibliography}{51}
\providecommand{\natexlab}[1]{#1}
\providecommand{\url}[1]{\texttt{#1}}
\expandafter\ifx\csname urlstyle\endcsname\relax
  \providecommand{\doi}[1]{doi: #1}\else
  \providecommand{\doi}{doi: \begingroup \urlstyle{rm}\Url}\fi

\bibitem[Wang et~al.(2023)Wang, Fu, Du, et~al.]{wang2023scientificdiscovery}
Hanchen Wang, Tianfan Fu, Yuanqi Du, et~al.
\newblock Scientific discovery in the age of artificial intelligence.
\newblock \emph{Nature}, 620:\penalty0 47--60, 2023.
\newblock \doi{10.1038/s41586-023-06221-2}.

\bibitem[Gao et~al.(2024)Gao, Fang, Huang, et~al.]{gao2024empowering}
Shanghua Gao, Ada Fang, Yepeng Huang, et~al.
\newblock Empowering biomedical discovery with {AI} agents.
\newblock \emph{Cell}, 187:\penalty0 6125--6151, 2024.
\newblock \doi{10.1016/j.cell.2024.09.022}.

\bibitem[Huang et~al.(2026)Huang, Zhang, Wang, Qu, Lu, Roohani, Li, Qiu, Zhang, Di, et~al.]{huang2025biomni}
Kexin Huang, Serena Zhang, Hanchen Wang, Yuanhao Qu, Yingzhou Lu, Yusuf Roohani, Ryan Li, Lin Qiu, Junze Zhang, Yin Di, et~al.
\newblock Autonomous biomedical research with an artificial intelligence agent.
\newblock \emph{Science}, 2026.
\newblock \doi{10.1126/science.adz4351}.

\bibitem[Swanson et~al.(2025)Swanson, Wu, Bulaong, et~al.]{swanson2025virtuallab}
Kyle Swanson, Wesley Wu, Nash~L. Bulaong, et~al.
\newblock The virtual lab of {AI} agents designs new {SARS-CoV-2} nanobodies.
\newblock \emph{Nature}, 646:\penalty0 716--723, 2025.
\newblock \doi{10.1038/s41586-025-09442-9}.

\bibitem[Van~Noorden and Perkel(2023)]{vannoorden2023aiscience}
Richard Van~Noorden and Jeffrey~M. Perkel.
\newblock {AI} and science: what 1,600 researchers think.
\newblock \emph{Nature}, 621:\penalty0 672--675, 2023.
\newblock \doi{10.1038/d41586-023-02980-0}.

\bibitem[Yang et~al.(2025)Yang, Kotoge, Piao, Chen, Zhu, Gao, Matsubara, Sakurai, and Sun]{2025mlomics}
Ziwei Yang, Rikuto Kotoge, Xihao Piao, Zheng Chen, Lingwei Zhu, Peng Gao, Yasuko Matsubara, Yasushi Sakurai, and Jimeng Sun.
\newblock Mlomics: Cancer multi-omics database for machine learning.
\newblock \emph{Scientific Data}, 12\penalty0 (1):\penalty0 1--9, 2025.

\bibitem[ATN~Nair et~al.(2022)ATN~Nair, Wesolowska, Brorsson, Lathika~Rajendrakumar, Hapca, Gan, Dawed, Donnelly, McCrimmon, Doney, Palmer, Mohan, Anjana, Hattersley, Dennis, and Pearson]{rfordrugdiscovery}
Anand ATN~Nair, Agata Wesolowska, Caroline Brorsson, Aravind Lathika~Rajendrakumar, Simona Hapca, Sushrima Gan, Adem~Yesuf Dawed, Louise Donnelly, Rory McCrimmon, Alex Doney, Colin Palmer, Viswanathan Mohan, Ranjit Anjana, Andrew Hattersley, John Dennis, and Ewan Pearson.
\newblock Heterogeneity in phenotype, disease progression and drug response in type 2 diabetes.
\newblock \emph{Nature Medicine}, pages 1--7, 2022.

\bibitem[Higgins et~al.(2022)Higgins, Thrush, Wang, Minteer, Kuo, Wang, Niimi, Sturm, Lin, Moore, Bandinelli, Vinkers, Vermetten, Rutten, Geuze, Okhuijsen-Pfeifer, van~der Horst, Schreiter, Gutwinski, and Levine]{rforclinical}
Albert Higgins, Chen, Kyra Thrush, Yunzhang Wang, Christopher Minteer, Pei-Lun Kuo, Meng Wang, Peter Niimi, Gabriel Sturm, Jue Lin, Ann Moore, Stefania Bandinelli, Christiaan Vinkers, Eric Vermetten, Bart Rutten, Elbert Geuze, Cynthia Okhuijsen-Pfeifer, Marte van~der Horst, Stefanie Schreiter, Stefan Gutwinski, and Morgan Levine.
\newblock A computational solution for bolstering reliability of epigenetic clocks: Implications for clinical trials and longitudinal tracking.
\newblock \emph{Nature Aging}, pages 1--18, 2022.

\bibitem[{R Consortium}(2025)]{rconsortium2025ectd}
{R Consortium}.
\newblock Expanded fda ectd file format support for r packages.
\newblock \url{https://r-consortium.org/posts/expanded-fda-ectd-file-format-support-for-r-packages/}, 2025.
\newblock Accessed: 2025-12-08.

\bibitem[Miller(2006)]{miller2006nightmare}
Greg Miller.
\newblock A scientist's nightmare: Software problem leads to five retractions.
\newblock \emph{Science}, 314:\penalty0 1856--1857, 2006.
\newblock \doi{10.1126/science.314.5807.1856}.

\bibitem[Ziemann et~al.(2016)Ziemann, Eren, and El-Osta]{ziemann2016genename}
Mark Ziemann, Yotam Eren, and Assam El-Osta.
\newblock Gene name errors are widespread in the scientific literature.
\newblock \emph{Genome Biology}, 17:\penalty0 177, 2016.
\newblock \doi{10.1186/s13059-016-1044-7}.

\bibitem[Messeri and Crockett(2024)]{messeri2024illusions}
Lisa Messeri and M.~J. Crockett.
\newblock Artificial intelligence and illusions of understanding in scientific research.
\newblock \emph{Nature}, 627:\penalty0 49--58, 2024.
\newblock \doi{10.1038/s41586-024-07146-0}.

\bibitem[Giorgi et~al.(2022)Giorgi, Ceraolo, and Mercatelli]{Giorgi2022RLanguageBioinformatics}
Federico~M. Giorgi, Carmine Ceraolo, and Daniele Mercatelli.
\newblock The {R} language: An engine for bioinformatics and data science.
\newblock \emph{Life (Basel)}, 12\penalty0 (5):\penalty0 648, 2022.

\bibitem[Chen et~al.(2021)Chen, Tworek, Jun, Yuan, Pinto, Kaplan, Edwards, Burda, Joseph, Brockman, et~al.]{chen2021evaluating}
Mark Chen, Jerry Tworek, Heewoo Jun, Qiming Yuan, Henrique Ponde de~Oliveira Pinto, Jared Kaplan, Harri Edwards, Yuri Burda, Nicholas Joseph, Greg Brockman, et~al.
\newblock Evaluating large language models trained on code.
\newblock \emph{arXiv preprint arXiv:2107.03374}, 2021.

\bibitem[Austin et~al.(2021)Austin, Odena, Nye, Bosma, Michalewski, Dohan, Jiang, Cai, Terry, Le, et~al.]{austin2021program}
Jacob Austin, Augustus Odena, Maxwell Nye, Maarten Bosma, Henryk Michalewski, David Dohan, Ellen Jiang, Carrie Cai, Michael Terry, Quoc Le, et~al.
\newblock Program synthesis with large language models.
\newblock \emph{arXiv preprint arXiv:2108.07732}, 2021.

\bibitem[Lai et~al.(2023)Lai, Li, Wang, Zhang, Zhong, Zettlemoyer, Yih, Fried, Wang, and Yu]{lai2023ds}
Yuhang Lai, Chengxi Li, Yiming Wang, Tianyi Zhang, Ruiqi Zhong, Luke Zettlemoyer, Wen-tau Yih, Daniel Fried, Sida Wang, and Tao Yu.
\newblock Ds-1000: A natural and reliable benchmark for data science code generation.
\newblock In \emph{International Conference on Machine Learning}, pages 18319--18345. PMLR, 2023.

\bibitem[Zhuo et~al.(2025)Zhuo, Vu, Chim, Hu, Yu, Widyasari, Yusuf, Zhan, He, Paul, Brunner, Gong, Hoang, Zebaze, Hong, Li, Kaddour, Xu, Zhang, Yadav, Jain, Gu, Cheng, Liu, Liu, Wang, Lo, Hui, Muennighoff, Fried, Du, de~Vries, and Werra]{zhuo2025bigcodebench}
Terry~Yue Zhuo, Minh~Chien Vu, Jenny Chim, Han Hu, Wenhao Yu, Ratnadira Widyasari, Imam Nur~Bani Yusuf, Haolan Zhan, Junda He, Indraneil Paul, Simon Brunner, Chen Gong, Thong Hoang, Armel~Randy Zebaze, Xiaoheng Hong, Wen-Ding Li, Jean Kaddour, Ming Xu, Zhihan Zhang, Prateek Yadav, Naman Jain, Alex Gu, Zhoujun Cheng, Jiawei Liu, Qian Liu, Zijian Wang, David Lo, Binyuan Hui, Niklas Muennighoff, Daniel Fried, Xiaoning Du, Harm de~Vries, and Leandro~Von Werra.
\newblock Bigcodebench: Benchmarking code generation with diverse function calls and complex instructions.
\newblock In \emph{The Thirteenth International Conference on Learning Representations}, 2025.

\bibitem[Tian et~al.(2024)Tian, Gao, Zhang, Chen, Fan, Guo, Haas, Ji, Krongchon, Li, Liu, Luo, Ma, Tong, Trinh, Tian, Wang, Wu, Xiong, Yin, Zhu, Lieret, Lu, Liu, Du, Tao, Press, Callan, Huerta, and Peng]{tian2024scicode}
Minyang Tian, Luyu Gao, Shizhuo~Dylan Zhang, Xinan Chen, Cunwei Fan, Xuefei Guo, Roland Haas, Pan Ji, Kittithat Krongchon, Yao Li, Shengyan Liu, Di~Luo, Yutao Ma, Hao Tong, Kha Trinh, Chenyu Tian, Zihan Wang, Bohao Wu, Yanyu Xiong, Shengzhu Yin, Minhui Zhu, Kilian Lieret, Yanxin Lu, Genglin Liu, Yufeng Du, Tianhua Tao, Ofir Press, Jamie Callan, Eliu~A Huerta, and Hao Peng.
\newblock Scicode: A research coding benchmark curated by scientists.
\newblock In \emph{The Thirty-eighth Conference on Neural Information Processing Systems Datasets and Benchmarks Track}, 2024.
\newblock URL \url{https://openreview.net/forum?id=ADLaALtdoG}.

\bibitem[Tang et~al.(2024)Tang, Qian, Gao, Chen, Chen, and Gerstein]{BioCoder}
Xiangru Tang, Bill Qian, Rick Gao, Jiakang Chen, Xinyun Chen, and Mark~B Gerstein.
\newblock Biocoder: a benchmark for bioinformatics code generation with large language models.
\newblock \emph{Bioinformatics}, 40\penalty0 (Supplement 1):\penalty0 i266--i276, 2024.
\newblock \doi{10.1093/bioinformatics/btae230}.

\bibitem[Wang et~al.(2026)Wang, Danek, Yang, Chen, and Sun]{wang2026DSWizard}
Zifeng Wang, Benjamin Danek, Ziwei Yang, Zheng Chen, and Jimeng Sun.
\newblock Making large language models reliable data science programming copilots for biomedical research.
\newblock \emph{Nature Biomedical Engineering}, 2026.
\newblock \doi{10.1038/s41551-025-01587-2}.

\bibitem[Huang et~al.(2024{\natexlab{a}})Huang, Chen, Mishra, Zheng, Yu, Song, and Zhou]{huang2024cannot}
Jie Huang, Xinyun Chen, Swaroop Mishra, Huaixiu~Steven Zheng, Adams~Wei Yu, Xinying Song, and Denny Zhou.
\newblock Large language models cannot self-correct reasoning yet.
\newblock In \emph{The Twelfth International Conference on Learning Representations}, 2024{\natexlab{a}}.

\bibitem[Zhu et~al.(2025)Zhu, Li, Wu, Xing, Ma, Tang, Liu, Yang, Liu, Jiang, Zhang, Lin, Wang, Zhang, and Zhou]{zhu2025scalingtesttimeagents}
King Zhu, Hanhao Li, Siwei Wu, Tianshun Xing, Dehua Ma, Xiangru Tang, Minghao Liu, Jian Yang, Jiaheng Liu, Yuchen~Eleanor Jiang, Changwang Zhang, Chenghua Lin, Jun Wang, Ge~Zhang, and Wangchunshu Zhou.
\newblock Scaling test-time compute for llm agents.
\newblock \emph{arXiv preprint arXiv:2506.12928}, 2025.

\bibitem[Wan et~al.(2026)Wan, Fang, Li, Huo, Wang, Mi, Yu, and Lyu]{wan2026deepverifier}
Yuxuan Wan, Tianqing Fang, Zaitang Li, Yintong Huo, Wenxuan Wang, Haitao Mi, Dong Yu, and Michael~R. Lyu.
\newblock Inference-time scaling of verification: Self-evolving deep research agents via test-time rubric-guided verification.
\newblock \emph{arXiv preprint arXiv:2601.15808}, 2026.

\bibitem[Wang et~al.(2025)Wang, Cao, Danek, Jin, Lu, and Sun]{wang2025trialmind}
Zifeng Wang, Lang Cao, Benjamin Danek, Qiao Jin, Zhiyong Lu, and Jimeng Sun.
\newblock Accelerating clinical evidence synthesis with large language models.
\newblock \emph{npj Digital Medicine}, 8, 2025.
\newblock \doi{10.1038/s41746-025-01840-7}.

\bibitem[{Anthropic}(2025)]{anthropic2025claudecode}
{Anthropic}.
\newblock Claude code.
\newblock \url{https://github.com/anthropics/claude-code}, 2025.
\newblock Accessed 2026.

\bibitem[{OpenAI}(2025)]{openai2025codexcli}
{OpenAI}.
\newblock Codex cli.
\newblock \url{https://github.com/openai/codex}, 2025.
\newblock Accessed 2026.

\bibitem[Yang et~al.(2024)Yang, Jimenez, Wettig, Lieret, Yao, Narasimhan, and Press]{yangswe}
John Yang, Carlos~E Jimenez, Alexander Wettig, Kilian Lieret, Shunyu Yao, Karthik Narasimhan, and Ofir Press.
\newblock Swe-agent: Agent-computer interfaces enable automated software engineering.
\newblock \emph{Advances in Neural Information Processing Systems}, 2024.

\bibitem[Yao et~al.(2023)Yao, Zhao, Yu, Du, Shafran, Narasimhan, and Cao]{yao2023react}
Shunyu Yao, Jeffrey Zhao, Dian Yu, Nan Du, Izhak Shafran, Karthik Narasimhan, and Yuan Cao.
\newblock {ReAct}: Synergizing reasoning and acting in language models.
\newblock In \emph{International Conference on Learning Representations (ICLR)}, 2023.

\bibitem[Gao et~al.(2025)Gao, Zhu, Sui, Kong, Aldogom, Huang, Noori, Shamji, Parvataneni, Tsiligkaridis, and Zitnik]{gao2025tooluni_1}
Shanghua Gao, Richard Zhu, Pengwei Sui, Zhenglun Kong, Sufian Aldogom, Yepeng Huang, Ayush Noori, Reza Shamji, Krishna Parvataneni, Theodoros Tsiligkaridis, and Marinka Zitnik.
\newblock Democratizing ai scientists using tooluniverse.
\newblock \emph{arXiv preprint arXiv:2509.23426}, 2025.

\bibitem[Liu et~al.(2026)Liu, Zhou, Du, He, Zhang, Shen, et~al.]{liu2026singlecellagents}
Yang Liu, Lu~Zhou, Xiawei Du, Ruikun He, Xuguang Zhang, Rongbo Shen, et~al.
\newblock Benchmarking llm-based agents for single-cell omics analysis.
\newblock \emph{Genome Biology}, 27:\penalty0 123, 2026.
\newblock \doi{10.1186/s13059-026-03998-z}.

\bibitem[Liu et~al.(2025)Liu, Chen, Zhang, and Wang]{liu2025genotex}
Haoyang Liu, Shuyu Chen, Ye~Zhang, and Haohan Wang.
\newblock {GenoTEX}: A benchmark for automated gene expression data analysis in alignment with bioinformaticians, 2025.
\newblock URL \url{https://arxiv.org/abs/2406.15341}.

\bibitem[Ahmed et~al.(2021)Ahmed, Allen, Bhat, Burra, Fliege, Hart, Heldenbrand, Hudson, et~al.]{ahmed2021workflow}
Azza~E. Ahmed, Joshua~M. Allen, Tajesvi Bhat, Prakruthi Burra, Christina~E. Fliege, Steven~N. Hart, Jacob~R. Heldenbrand, Matthew~E. Hudson, et~al.
\newblock Design considerations for workflow management systems use in production genomics research and the clinic.
\newblock \emph{Scientific Reports}, 11:\penalty0 21680, 2021.
\newblock \doi{10.1038/s41598-021-99288-8}.

\bibitem[Khan et~al.(2019)Khan, Soiland-Reyes, Sinnott, Lonie, Goble, and Crusoe]{khan2019cwlprov}
Farah~Zaib Khan, Stian Soiland-Reyes, Richard~O. Sinnott, Andrew Lonie, Carole Goble, and Michael~R. Crusoe.
\newblock Sharing interoperable workflow provenance: A review of best practices and their practical application in {CWLProv}.
\newblock \emph{GigaScience}, 8\penalty0 (11), 2019.
\newblock \doi{10.1093/gigascience/giz095}.

\bibitem[Caliskan et~al.(2023)Caliskan, Dangwal, and Dandekar]{caliskan2023metadata}
Aylin Caliskan, Seema Dangwal, and Thomas Dandekar.
\newblock Metadata integrity in bioinformatics: Bridging the gap between data and knowledge.
\newblock \emph{Computational and Structural Biotechnology Journal}, 21:\penalty0 4895--4913, 2023.
\newblock \doi{10.1016/j.csbj.2023.10.006}.

\bibitem[Gr{\"u}ning et~al.(2018)Gr{\"u}ning, Chilton, K{\"o}ster, Dale, Soranzo, van~den Beek, Goecks, Backofen, Nekrutenko, and Taylor]{gruning2018reproducibility}
Bj{\"o}rn Gr{\"u}ning, John Chilton, Johannes K{\"o}ster, Ryan Dale, Nicola Soranzo, Marius van~den Beek, Jeremy Goecks, Rolf Backofen, Anton Nekrutenko, and James Taylor.
\newblock Practical computational reproducibility in the life sciences.
\newblock \emph{Cell Systems}, 6\penalty0 (6):\penalty0 631--635, 2018.
\newblock \doi{10.1016/j.cels.2018.03.014}.

\bibitem[Mialon et~al.(2023)Mialon, Fourrier, Wolf, LeCun, and Scialom]{mialon2023gaia}
Gr{\'e}goire Mialon, Cl{\'e}mentine Fourrier, Thomas Wolf, Yann LeCun, and Thomas Scialom.
\newblock Gaia: a benchmark for general ai assistants.
\newblock In \emph{The Twelfth International Conference on Learning Representations}, 2023.

\bibitem[Huang et~al.(2024{\natexlab{b}})Huang, Vora, Liang, and Leskovec]{huang2024mlagentbench}
Qian Huang, Jian Vora, Percy Liang, and Jure Leskovec.
\newblock Mlagentbench: Evaluating language agents on machine learning experimentation.
\newblock \emph{arXiv preprint arXiv:2310.03302}, 2024{\natexlab{b}}.

\bibitem[Chan et~al.(2024)Chan, Chowdhury, Jaffe, Aung, Sherburn, Mays, Starace, Liu, Maksin, Patwardhan, Weng, and M{\k{a}}dry]{chan2024mlebench}
Jun~Shern Chan, Neil Chowdhury, Oliver Jaffe, James Aung, Dane Sherburn, Evan Mays, Giulio Starace, Kevin Liu, Leon Maksin, Tejal Patwardhan, Lilian Weng, and Aleksander M{\k{a}}dry.
\newblock Mle-bench: Evaluating machine learning agents on machine learning engineering.
\newblock \emph{arXiv preprint arXiv:2410.07095}, 2024.

\bibitem[Chen et~al.(2025)Chen, Chen, Ning, Zhang, Wang, Yu, Li, Liao, Wei, Lu, Dey, Xue, Baker, Burns, Adu-Ampratwum, Huang, Ning, Gao, Su, and Sun]{chen2025scienceagentbench}
Ziru Chen, Shijie Chen, Yuting Ning, Qianheng Zhang, Boshi Wang, Botao Yu, Yifei Li, Zeyi Liao, Chen Wei, Zitong Lu, Vishal Dey, Mingyi Xue, Frazier~N. Baker, Benjamin Burns, Daniel Adu-Ampratwum, Xuhui Huang, Xia Ning, Song Gao, Yu~Su, and Huan Sun.
\newblock Scienceagentbench: Toward rigorous assessment of language agents for data-driven scientific discovery.
\newblock In \emph{The Thirteenth International Conference on Learning Representations}, 2025.

\bibitem[Boiko et~al.(2023)Boiko, MacKnight, Kline, and Gomes]{boiko2023autonomous}
Daniil~A. Boiko, Robert MacKnight, Ben Kline, and Gabriel dos~Passos Gomes.
\newblock Autonomous chemical research with large language models.
\newblock \emph{Nature}, 2023.
\newblock \doi{10.1038/s41586-023-06792-0}.

\bibitem[Bran et~al.(2024)Bran, Cox, Schilter, Baldassari, White, and Schwaller]{bran2024augmenting}
Andres~M. Bran, Sam Cox, Oliver Schilter, Carlo Baldassari, Andrew~D. White, and Philippe Schwaller.
\newblock Augmenting large language models with chemistry tools.
\newblock \emph{Nature Machine Intelligence}, 2024.
\newblock \doi{10.1038/s42256-024-00832-8}.

\bibitem[Wu et~al.(2025)Wu, Wang, Ming, An, Wan, Chen, Lin, Li, Xie, and Zhou]{wu2025chematagent}
Mengsong Wu, Yafei Wang, Yidong Ming, Yuqi An, Yuwei Wan, Wenliang Chen, Binbin Lin, Yuqiang Li, Tong Xie, and Dongzhan Zhou.
\newblock Chematagent: Enhancing llms for chemistry and materials science through tree-search based tool learning.
\newblock \emph{arXiv preprint arXiv:2506.07551}, 2025.

\bibitem[Laurent et~al.(2024)Laurent, Janizek, Ruzo, Hinks, Hammerling, Narayanan, Ponnapati, White, and Rodriques]{laurent2024labbench}
Jon~M. Laurent, Joseph~D. Janizek, Michael Ruzo, Michaela~M. Hinks, Michael~J. Hammerling, Siddharth Narayanan, Manvitha Ponnapati, Andrew~D. White, and Samuel~G. Rodriques.
\newblock Lab-bench: Measuring capabilities of language models for biology research.
\newblock \emph{arXiv preprint arXiv:2407.10362}, 2024.

\bibitem[Qu et~al.(2026)Qu, Lu, Tu, Zhang, She, Shaw, Shih, Zhao, Shen, Yang, Yan, Zhang, Wu, Li, Zhou, Wang, Ma, Cong, Hu, Jiang, Dong, Peng, Leskovec, and Huang]{qu2026biomnibench}
Yuanhao Qu, Yingzhou Lu, Xinming Tu, Serena Zhang, Tianwei She, Alexander~Glenn Shaw, Jou-Ho Shih, Bingqing Zhao, Minjie Shen, Haochen Yang, Jielin Yan, Rongchuan Zhang, Xinze Wu, Tingting Li, Bin Zhou, Ning Wang, Adam Ma, Le~Cong, Xiaobo Hu, Yuan Jiang, Jiayun Dong, Tao Peng, Jure Leskovec, and Kexin Huang.
\newblock Biomnibench: Process-level evaluation of llm agents for real-world biomedical research.
\newblock \emph{bioRxiv}, 2026.
\newblock \doi{10.64898/2026.05.12.724604}.

\bibitem[Li and Ho(2026)]{li2026genebench}
Jeremiah~H. Li and Andrew Ho.
\newblock Genebench: Assessing ai agents for multi-stage inference problems in genomics and quantitative biology.
\newblock \emph{bioRxiv}, 2026.
\newblock \doi{10.64898/2026.04.22.720113}.

\bibitem[Mitchener et~al.(2025)Mitchener, Laurent, Andonian, Tenmann, Narayanan, Wellawatte, White, Sani, and Rodriques]{mitchener2025bixbench}
Ludovico Mitchener, Jon~M. Laurent, Alex Andonian, Benjamin Tenmann, Siddharth Narayanan, Geemi~P. Wellawatte, Andrew White, Lorenzo Sani, and Samuel~G. Rodriques.
\newblock Bixbench: a comprehensive benchmark for llm-based agents in computational biology.
\newblock \emph{arXiv preprint arXiv:2503.00096}, 2025.

\bibitem[{Anthropic}(2026)]{anthropic2026biomysterybench}
{Anthropic}.
\newblock Evaluating claude's bioinformatics research capabilities with biomysterybench.
\newblock \url{https://www.anthropic.com/research/Evaluating-Claude-For-Bioinformatics-With-BioMysteryBench}, 2026.
\newblock Accessed: 2026-07-16.

\bibitem[Li et~al.(2026)Li, Zhang, Du, Song, Wang, Aukenov, Thomas, Sailaukan, Yang, Chen, Dong, Zhang, Zhang, and Song]{li2026bioxarena}
Loka Li, Duzhen Zhang, Xingbo Du, Leonard Song, Zixiao Wang, Assanali Aukenov, Noel Thomas, Shakhnazar Sailaukan, Yonghan Yang, Feilong Chen, Jiahua Dong, Kun Zhang, Bin Zhang, and Le~Song.
\newblock Bioxarena: Benchmarking llm agents on multi-modal biomedical machine learning tasks.
\newblock \emph{arXiv preprint arXiv:2605.15766}, 2026.
\newblock \doi{10.48550/arXiv.2605.15766}.

\bibitem[Huber et~al.(2015)Huber, Carey, Gentleman, Anders, Carlson, Carvalho, Bravo, Davis, Gatto, Girke, Gottardo, Hahne, Hansen, Irizarry, Lawrence, Love, MacDonald, Obenchain, Oles, Pages, Reyes, Shannon, Smyth, Tenenbaum, Waldron, and Morgan]{Huber2015Bioconductor}
Wolfgang Huber, Vincent~J. Carey, Robert Gentleman, Simon Anders, Marc Carlson, Benilton~S. Carvalho, Hector~Corrada Bravo, Sean Davis, Laurent Gatto, Thomas Girke, Raphael Gottardo, Florian Hahne, Kasper~D. Hansen, Rafael~A. Irizarry, Michael Lawrence, Michael~I. Love, James MacDonald, Valerie Obenchain, Andrzej~K. Oles, Herve Pages, Alejandro Reyes, Paul Shannon, Gordon~K. Smyth, Dan Tenenbaum, Levi Waldron, and Martin Morgan.
\newblock Orchestrating high-throughput genomic analysis with bioconductor.
\newblock \emph{Nature Methods}, 12\penalty0 (2):\penalty0 115--121, 2015.
\newblock \doi{10.1038/nmeth.3252}.

\bibitem[{Pharmaverse Working Group}(2025)]{pharmaverse}
{Pharmaverse Working Group}.
\newblock {Pharmaverse}.
\newblock \url{https://pharmaverse.org}, 2025.
\newblock Accessed: 2026-06-20.

\bibitem[Shinn et~al.(2024)Shinn, Cassano, Gopinath, Narasimhan, and Yao]{shinn2024reflexion}
Noah Shinn, Federico Cassano, Ashwin Gopinath, Karthik Narasimhan, and Shunyu Yao.
\newblock Reflexion: Language agents with verbal reinforcement learning.
\newblock \emph{Advances in Neural Information Processing Systems}, 36, 2024.

\end{thebibliography}

\clearpage
\appendix
\setcounter{tocdepth}{1}
\section*{Supplementary Information}
\captionsetup[figure]{name=Supplementary Fig.}
\captionsetup[table]{name=Supplementary Table}
\setcounter{figure}{0}
\setcounter{table}{0}

\section{Benchmark construction}
\label{app:benchmark_construction}

\method\ tasks are constructed from package-grounded biomedical R workflows.
Each benchmark instance contains a task instruction, structured inputs, a reference solution, expected outputs and a grading specification.
The public release freezes the final task manifest, which records task ID, domain, package, method category, input modalities, expected output files, checker type and inclusion status.
The released benchmark contains 149 Bioinformatics tasks and 147 Clinical Study tasks. Task identifiers are stable across releases and therefore not contiguous.

\section{Evaluation design}
\label{app:evaluation}

All settings are graded by the same evaluator and checkers.
Direct LLMs receive the task instruction and a description of the inputs; each produces three independent samples, scored by Pass@1 (the mean over samples) and Pass@3.
Managed coding agents and mini-SWE-agent receive the same instruction and the input files and are scored by Pass@1.
Open-source agent frameworks were run in two modes.
In the independent mode (Pass@3), three runs start from the original task and cannot see one another's results.
In the sequential mode (Feedback@3), one run may use up to three generate-and-execute rounds; each round receives filtered feedback from the previous one, and the run stops at the first pass.
The main-text figures use only the independent mode, and the two modes are not pooled. Feedback@3 task pass rates on Clinical Study and Bioinformatics are: Biomni 38.8\% and 56.4\%; ToolUniverse 33.3\% and 47.0\%; ReAct 30.6\% and 36.2\%; DSWizard 27.9\% and 53.0\%; CodeGen 24.5\% and 44.3\%.
Feedback@3 exceeds the single-attempt Pass@1 of the same framework (mean of the three independent samples; 22.2--34.5\% on Clinical Study and 30.4--42.7\% on Bioinformatics) in all ten framework--track pairs, but falls below the independent Pass@3 in eight; only Biomni (56.4\% versus 55.7\%) and DSWizard (53.0\% versus 43.6\%) on Bioinformatics do better with sequential feedback. The two protocols also differ in temperature (0.0 for Feedback@3, 1.0 for independent samples), so the comparison is descriptive (source data: \texttt{feedback3\_vs\_independent.csv}).
Claude Opus 4.8 results were obtained by regrading its archived code with the same evaluator, without new generation.

\begin{table}[htbp]
\centering
\caption{\textbf{Generation and candidate-handling protocols.} The table distinguishes
independent samples from sequential repair rounds and records where historical
generation metadata are incomplete. All rows are graded from immutable saved R
programs; evaluation itself makes no model call.}
\label{tab:generation_protocol}
\small
\setlength{\tabcolsep}{3.5pt}
\begin{tabularx}{\textwidth}{L{0.18\textwidth}L{0.18\textwidth}>{\RaggedRight\arraybackslash}X>{\RaggedRight\arraybackslash}X}
\toprule
\textbf{Protocol} & \textbf{Budget} & \textbf{Information available during generation} & \textbf{Saved-candidate and provenance rule} \\
\midrule
Direct LLM & Three independent candidate records per task; Pass@1 (mean) and Pass@3 & Task instruction and required relative paths. Clinical “simple plus inputs” prompts also embed readable input previews. No reference output or checker result is supplied. & Exact prompt, raw response and extracted R program are archived. Matched GPT-5.5 and Sonnet summaries record candidate 0 reused from Pass@1 and candidates 1--2 at temperature 0.7. \\
\addlinespace
Recovered Opus 4.8 & Three archived candidate records per task; Pass@1 (mean) and Pass@3 & The archived prompts follow the same task and path contract, including Clinical input previews. & Regraded from the saved \texttt{solution} field with no model call. The archive does not contain the complete API request settings, so sampling-parameter equivalence is not asserted. \\
\addlinespace
Managed coding agent & One final program per task; Pass@1 & Task instruction plus an input-only workspace. The agent may inspect inputs, edit files and run local R tests, but cannot see reference outputs. & The final workspace \texttt{solution.R} is frozen and evaluated once. Absence of a usable final file is a non-pass. \\
\addlinespace
Open-source agent, independent & Three independent runs per task; Pass@1 (mean) and Pass@3 & Released task prompt and task inputs; each run starts without execution feedback from another sample. & The runner configuration uses temperature 1.0 when $k>1$; each saved program remains a separate sample, and the task passes if at least one of the three runs passes. \\
\addlinespace
Open-source agent, Feedback@3 & One agent run of up to three sequential generate--execute rounds; one task outcome & The next round receives sanitized status, standard error and readable candidate-output excerpts. Gold values, reference outputs and checker details are removed. & Temperature 0.0; the loop stops at the first pass or after round 3. The task passes if any dependent round passes; this is not Pass@3 from independent samples. \\
\bottomrule
\end{tabularx}
\end{table}

\begin{table}[htbp]
\centering
\captionsetup{skip=4pt}
\caption{\textbf{Checker specification in the frozen paper evaluator.} A required
output file must exist under the filename stated in the prompt; every required output file
must pass for the task to pass. Extra output files are ignored, but extra columns
inside a required table fail the schema check. A byte-identical file always
passes; the rules below apply otherwise. Numeric values use absolute $10^{-6}$ plus relative $10^{-3}$ of the reference
value in every format except strict RDS data frames, which use R \texttt{all.equal()} with tolerance $10^{-3}$.}
\label{tab:comparator_spec}
\small
\setlength{\tabcolsep}{4pt}
\begin{tabularx}{\textwidth}{L{0.14\textwidth}>{\RaggedRight\arraybackslash}X>{\RaggedRight\arraybackslash}X}
\toprule
\textbf{Output} & \textbf{Pass rule} & \textbf{Ordering and example} \\
\midrule
CSV/TSV & Same shape and column-name set. Numeric cells use \texttt{rtol=1e-3}, \texttt{atol=1e-6} and identical missing-value locations; other cells are exact after trimming outer whitespace. Delimiter, R row-name serialization and ISO-8601 \texttt{T}/\texttt{Z} notation are reconciled. Column names must match exactly, except for output files flagged in the evaluator configuration as having column names the prompt does not state (30 files), whose columns are matched by value. & Column order and sortable row order are ignored by default. Reordered rows may pass, whereas a missing or additional CDISC column fails. \\
\addlinespace
RDS, strict & Serialized identity passes directly. Non-identical data frames require the same ordered column names and row count; numeric columns use R \texttt{all.equal()} with tolerance \texttt{1e-3}, and other columns are compared as character vectors. Other object types must be identical. & Data-frame rows are not reordered. Attribute-only differences may pass when the data-frame content rule succeeds. Seurat command logs are ignored; Cox models are compared on coefficients, variance, log-likelihood and $n$. \\
\addlinespace
RDS, structural checker & For RDS-only tasks, class, S4 status, length, dimensions, names and slots must match, together with class-specific assay, metadata or sample signatures. When another non-RDS reference output is present, the RDS check requires class agreement. & Recognized classes include SummarizedExperiment, ExpressionSet, VCF, gene-set collections and phyloseq. A different assay name or dimension fails the full structural check. \\
\addlinespace
JSON & Same keys and array lengths; strings exact, numbers within tolerance; a length-one array equals its scalar. & Key order and formatting are ignored; a missing key or changed value fails. \\
\addlinespace
VCF, MAF & VCF: header columns, every record field and the \texttt{\#\#contig} set agree. MAF: a table after comment lines. & Other \texttt{\#\#} meta lines (date, source) are ignored, as is entry order within FILTER and INFO. \\
\addlinespace
FASTA, FASTQ & Ordered records with identical identifiers, sequences and (FASTQ) qualities; sequences are case-sensitive. & Line wrapping, the FASTQ \texttt{+} line and gzip compression are ignored; reordered records fail. \\
\addlinespace
Newick & Same rooted topology and labels; branch lengths within tolerance. & Child order is ignored; re-rooting fails. \\
\addlinespace
GMT, TXT & GMT: the same set of (name, description, gene multiset). TXT: line by line, with numeric tokens within tolerance. & Set and gene order are ignored in GMT; trailing whitespace and trailing blank lines are ignored in TXT. \\
\addlinespace
Other files & Required filename and exact byte equality. & Formats without a parser, such as images. \\
\bottomrule
\end{tabularx}
\end{table}

\section{Full result tables and source data}
\label{app:full_results}

The supplementary release contains frozen tables for:
\begin{itemize}
  \item Direct LLM Pass@1 and Pass@3 results by domain and model, including Opus, Sonnet and
  GPT-family rows.
  \item Coding-agent Pass@1 results by domain.
  \item Open-source agent multi-step loop results by domain.
  \item Per-task pass/fail outputs and classified-failure denominators.
\end{itemize}
All main results use the 147 Clinical Study and 149 Bioinformatics tasks of the release, and every denominator shown is recorded in the source data.
The source data also provide the point estimate and
two-sided Wilson 95\% confidence interval for every setting run once per task, and the averaged Pass@1 for three-sample settings, across all 50 evaluated setting--track pairs (including the sequential Feedback@3 rows).
They also provide the protocol-matched Clinical Study comparison of the two managed coding agents,
including the matched task count, both discordant counts, the paired percentage-
point difference and the two-sided exact McNemar $P$ value. These statistics are
rebuilt from the recorded task-level outcomes; the build makes no model call
and performs no new grading.

In the protocol-matched paired comparison of the two managed coding agents, 24
Clinical Study tasks passed only under Codex with GPT-5.5 and 5 only under
Claude Code. The 12.9-percentage-point difference (95\% CI 6.1--19.8) was
statistically significant (two-sided exact McNemar test, $P<0.001$), although
with one run per agent this test does not capture run-to-run variation. On
Bioinformatics, Codex with GPT-5.5 (63.8\%) reversed the Clinical Study ordering
of this pair (11 versus 25 discordant tasks relative to Claude Code; exact
McNemar test, $P=0.029$, not pre-specified).

\begin{table}[htbp]
\centering
\caption{\textbf{Selecting one of three direct-LLM samples by error-free execution or by the checker.} Pass rates (\%) when submitting a random sample (expected rate, Pass@1), the first sample, in sample order, whose script ran without error and wrote the required output (sample 0 if none did; first error-free) or a passing sample if any (checker, Pass@3). Recovered: share of the checker's gain over random selection that the first error-free choice recovers. The checker needs reference outputs, so it is available for evaluation and training but not at deployment. Source data: \texttt{verifier\_selection.csv}.}
\label{tab:verifier}
\small
\begin{tabular}{llrrrr}
\toprule
Track & Model & Random (Pass@1) & First error-free & Checker (Pass@3) & Recovered \\
\midrule
Clinical Study & Claude Opus 4.8 & 48.3 & 52.4 & 55.8 & 55\% \\
Clinical Study & Claude Sonnet 4.6 & 36.1 & 42.2 & 46.9 & 56\% \\
Clinical Study & GPT-5.5 & 31.5 & 38.8 & 43.5 & 60\% \\
Clinical Study & GLM-5.2 & 18.8 & 34.7 & 35.4 & 96\% \\
Clinical Study & Gemini 3.1 Pro & 53.3 & 60.5 & 65.3 & 60\% \\
Clinical Study & Grok-4.3 & 20.2 & 29.3 & 31.3 & 82\% \\
Clinical Study & Kimi K3 & 51.0 & 61.2 & 69.4 & 56\% \\
Clinical Study & Mean of 7 models & 37.0 & 45.6 & 49.7 & 68\% \\
\midrule
Bioinformatics & Claude Opus 4.8 & 62.4 & 63.8 & 68.5 & 22\% \\
Bioinformatics & Claude Sonnet 4.6 & 48.5 & 52.3 & 57.0 & 45\% \\
Bioinformatics & GPT-5.5 & 47.0 & 50.3 & 52.3 & 63\% \\
Bioinformatics & GLM-5.2 & 45.4 & 55.0 & 60.4 & 64\% \\
Bioinformatics & Kimi K3 & 52.6 & 57.0 & 61.1 & 53\% \\
Bioinformatics & Mean of 5 models & 51.2 & 55.7 & 59.9 & 52\% \\
\bottomrule
\end{tabular}
\end{table}

\section{Failure categories and classification}
\label{app:failure_taxonomy}

\begin{figure}[htbp]
  \centering
  \includegraphics[width=\linewidth]{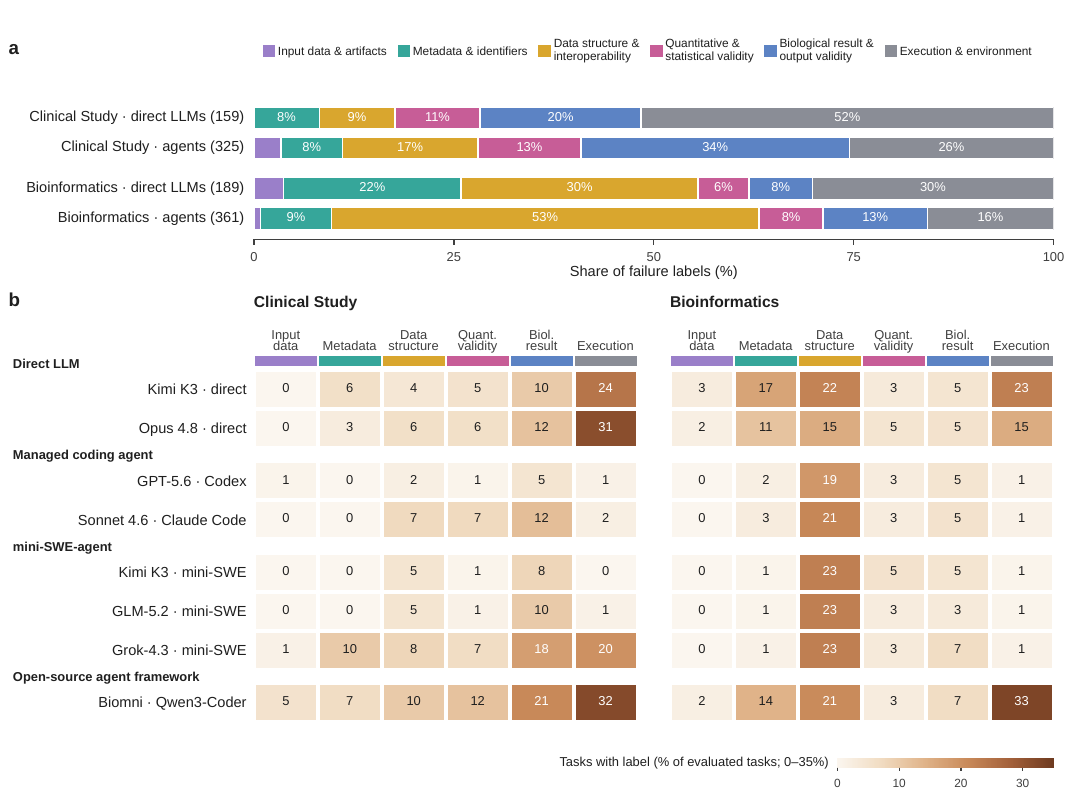}
  \caption{\textbf{Failure categories by setting.}
  \textbf{a}, Composition of the six non-exclusive labels, for direct LLMs and agents.
  \textbf{b}, Per-setting prevalence: each cell is the percentage of all evaluated tasks carrying the label. A failed task may carry several labels, so rows need not sum to the failure rate. Both panels count tasks rather than attempts: a task of a three-sample setting is counted as failed only if all three samples fail.}
  \label{fig:taxonomy_heatmap}
\end{figure}

Failed tasks are classified from execution logs and the checker's comparison reports into six non-exclusive categories: input data and artifacts; metadata, identifiers and annotation; data structure and interoperability; quantitative and statistical validity; biological result and output validity; and execution and environment.
A task's attempts are first combined under the setting's Pass@$k$ rule, and only tasks that remain failed are classified.
Because a task can carry several categories, category counts need not sum to the number of failed tasks.
The release provides the classification rules, the evidence behind every label and a task-level table of labels.
Typical mechanisms include Bioconductor S4 dispatch errors, fabricated
or unavailable packages, Pharmaverse function-signature mismatches, missing or
incorrect CDISC-style columns and incorrect values in output files after error-free
execution.
As shares of all labels assigned to failed tasks (Supplementary Fig.~\ref{fig:taxonomy_heatmap}a), execution and environment falls
from 51.6\% of the Clinical Study labels of direct LLMs to 25.5\% for agent
settings, whose most frequent Clinical Study category is biological result and
output validity (33.5\%). On Bioinformatics, data structure and
interoperability accounts for 53.5\% of the labels of agent settings.

\begin{table}[htbp]
\centering
\caption{\textbf{Tasks solved by none of the evaluated settings in any independent sample (Pass@1 runs and the three-sample Pass@3 records).} BIO\_0020 was solved only by Biomni's sequential Feedback@3 loop.}
\label{tab:unsolved}
\small
\begin{tabular}{lll}
\toprule
\textbf{Task} & \textbf{Package} & \textbf{Task name} \\
\midrule
CLIN\_0004 & admiral & censor\_source \\
CLIN\_0039 & admiral & date\_source \\
CLIN\_0086 & admiral & flag\_event \\
BIO\_0008 & Biobase & B007\_eset\_merge \\
BIO\_0017 & BiocGenerics & G003\_reduce\_columns \\
BIO\_0020 & BiocParallel & B003\_compare\_params \\
BIO\_0031 & Biostrings & SEQUENCE\_ANALYSIS\_BIOSTRINGS \\
BIO\_0057 & GenomeInfoDb & G001\_seqlevels\_style \\
BIO\_0075 & graph & G008\_correlation\_components \\
BIO\_0083 & GSEABase & G004\_overlap\_matrix \\
BIO\_0086 & GSEABase & G007\_membership\_matrix \\
BIO\_0141 & preprocessCore & P003\_target\_quantile \\
BIO\_0154 & ShortRead & FASTQ\_QUALITY\_CONTROL\_SHORTREAD \\
BIO\_0198 & transpror & S110\_PCA\_proteomics \\
BIO\_0206 & tximport & 16TRANSCRIPT\_ISOFORM\_TXIMPORT \\
\bottomrule
\end{tabular}
\end{table}

\section{Supplementary figures and the failure-transition table}
\label{app:supp_figures}

\begin{figure}[htbp]
  \centering
  \includegraphics[width=\linewidth]{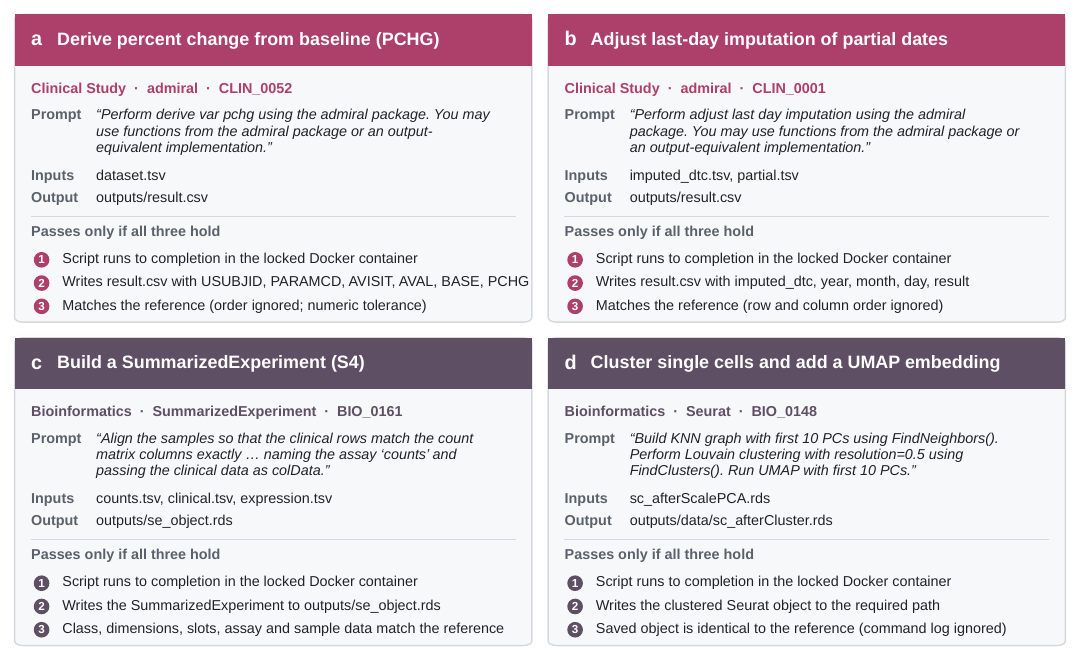}
  \caption{\textbf{Four released tasks and their pass conditions.}
  Each card gives the task's track, package and identifier, an abridged quotation of the released prompt (Clinical Study prompts also include a preview of each input file, not shown), the input and output files, and the three conditions a submission must meet: the script runs to completion, it writes the required output files and these files match the reference outputs under the evaluator's comparison rules (Supplementary Table~\ref{tab:comparator_spec}).
  \textbf{a,b}, Clinical Study tasks on the Pharmaverse package admiral that require a CSV with a fixed column schema.
  \textbf{c}, A Bioinformatics task that requires a Bioconductor S4 object (\texttt{SummarizedExperiment}), checked structurally.
  \textbf{d}, A Bioinformatics task that requires a clustered Seurat object saved as RDS, checked for identity apart from the command log.}
  \label{fig:sample_tasks}
\end{figure}

\begin{table}[htbp]
\centering
\caption{\textbf{Agent outcome by the error type of the same model's direct attempt.} Each cell gives tasks passed by the agent / tasks in that direct-outcome class (agent Pass@1). The direct outcome is that of the first direct sample; classes as in Methods. Pooled over models: Clinical Study 282/304 (92.8\%), 261/356 (73.3\%), 70/89 (78.7\%), 70/133 (52.6\%); Bioinformatics 267/289 (92.4\%), 35/65 (53.8\%), 64/88 (72.7\%), 51/154 (33.1\%).}
\label{tab:repair}
\small
\setlength{\tabcolsep}{3.5pt}
\resizebox{\linewidth}{!}{%
\begin{tabular}{lllllll}
\toprule
 & & & \multicolumn{4}{c}{Direct attempt} \\
\cmidrule(lr){4-7}
Track & Model & Agent & Passed & Crashed: interface & Crashed: other & Ran, silent error \\
\midrule
Clinical Study & GLM-5.2 & mini-SWE-agent & 26/27 (96\%) & 64/77 (83\%) & 16/19 (84\%) & 17/24 (71\%) \\
Clinical Study & Kimi K3 & mini-SWE-agent & 69/74 (93\%) & 33/38 (87\%) & 11/12 (92\%) & 14/23 (61\%) \\
Clinical Study & Sonnet 4.6 & Claude Code & 48/51 (94\%) & 33/49 (67\%) & 18/21 (86\%) & 9/26 (35\%) \\
Clinical Study & GPT-5.5 & Codex & 43/45 (96\%) & 62/74 (84\%) & 9/9 (100\%) & 13/19 (68\%) \\
Clinical Study & Grok-4.3 & mini-SWE-agent & 24/29 (83\%) & 43/86 (50\%) & 5/11 (45\%) & 6/21 (29\%) \\
Clinical Study & Gemini 3.1 Pro & mini-SWE-agent & 72/78 (92\%) & 26/32 (81\%) & 11/17 (65\%) & 11/20 (55\%) \\
Bioinformatics & GLM-5.2 & mini-SWE-agent & 59/65 (91\%) & 15/25 (60\%) & 25/29 (86\%) & 7/30 (23\%) \\
Bioinformatics & Kimi K3 & mini-SWE-agent & 77/81 (95\%) & 4/11 (36\%) & 12/17 (71\%) & 14/40 (35\%) \\
Bioinformatics & Sonnet 4.6 & Claude Code & 68/73 (93\%) & 9/12 (75\%) & 12/17 (71\%) & 20/47 (43\%) \\
Bioinformatics & GPT-5.5 & Codex & 63/70 (90\%) & 7/17 (41\%) & 15/25 (60\%) & 10/37 (27\%) \\
\bottomrule
\end{tabular}}
\end{table}

\begin{table}[htbp]
\centering
\caption{\textbf{Task-cluster bootstrap intervals for the difference between interface and silent errors.} Tasks are resampled with replacement within each track (2,000 replicates, fixed seed), with all records of a task kept together; intervals are percentile 95\% intervals (Methods). Transitions pool the same-model pairs of Supplementary Table~\ref{tab:repair}; agent runs are the 2,072 agent runs of Figs~\ref{fig:interface} and \ref{fig:silent}. pp, percentage points. Source data: \texttt{bootstrap\_asymmetry.csv}.}
\label{tab:bootstrap}
\small
\begin{tabular}{lrr}
\toprule
Statistic & Estimate & 95\% CI \\
\midrule
\multicolumn{3}{l}{\emph{Agent Pass@1 by outcome of the same model's direct attempt}} \\
Clinical Study, after interface crash (261/356) & 73.3\% & 67.5--78.7 \\
Clinical Study, after silent error (70/133) & 52.6\% & 42.5--62.8 \\
Clinical Study, difference & 20.7 pp & 9.5--31.5 \\
Bioinformatics, after interface crash (35/65) & 53.8\% & 38.5--69.0 \\
Bioinformatics, after silent error (51/154) & 33.1\% & 24.2--43.5 \\
Bioinformatics, difference & 20.7 pp & 2.6--38.0 \\
\midrule
\multicolumn{3}{l}{\emph{Agent runs}} \\
R error later cleared (830/876) & 94.7\% & 93.3--96.0 \\
Task passed after an R error (514/876) & 58.7\% & 54.2--63.0 \\
Difference, cleared minus passed & 36.1 pp & 31.5--40.8 \\
Interface error in submitted script, lookup: cleared (86/105) & 81.9\% & 74.3--88.6 \\
Interface error in submitted script, no lookup: cleared (81/122) & 66.4\% & 57.8--74.6 \\
Difference in clearing, lookup minus no lookup & 15.5 pp & 4.8--25.7 \\
Interface error in submitted script, lookup: passed (52/105) & 49.5\% & 38.5--60.2 \\
Interface error in submitted script, no lookup: passed (66/122) & 54.1\% & 43.5--64.5 \\
Difference in passing, lookup minus no lookup & $-4.6$ pp & $-17.9$ to 8.3 \\
Error-free end with every required file: silent error (476/1,849) & 25.7\% & 22.3--29.3 \\
\quad Clinical Study (172/843) & 20.4\% & 16.4--24.4 \\
\quad Bioinformatics (304/1,006) & 30.2\% & 24.6--36.0 \\
Silent errors ending error-free (476/491) & 96.9\% & 95.4--98.4 \\
Silent errors ending error-free with output read (417/491) & 84.9\% & 81.6--87.9 \\
Silent errors with output read at all (425/491) & 86.6\% & 83.3--89.5 \\
\bottomrule
\end{tabular}
\end{table}

\section{Case studies}
\label{app:case_studies}

Four cases (five tasks) from the archived code and agent runs make the two error types concrete (Supplementary Table~\ref{tab:cases}; Figs~\ref{fig:interface}a and \ref{fig:silent}d). Each shows one condition under which self-correction succeeds or fails. For each case, the source data contain the generated code, the checker's verdict and the relevant steps of the agent run.

\begin{table}[htbp]
\centering
\caption{\textbf{Four cases and what each shows.} Error type: the type of error the case concerns. Signal: what the environment told the agent about the error. Numbers refer to the four properties of self-correction in the Discussion.}
\label{tab:cases}
\small
\begin{tabularx}{\textwidth}{@{}p{0.13\textwidth}p{0.10\textwidth}>{\RaggedRight\arraybackslash}p{0.19\textwidth}>{\RaggedRight\arraybackslash}X>{\RaggedRight\arraybackslash}p{0.22\textwidth}@{}}
\toprule
Case & Error type & Signal & What happened & What it shows (property) \\
\midrule
BIO\_0054, BIO\_0047 & Interface & Error naming the missing function or slot & Agent listed package exports, printed the function source and help page, adapted the input class and passed & (1) Agents learn what the execution environment reveals \\
BIO\_0054 & Interface $\rightarrow$ silent & Same error & Agent substituted a same-named function from another package; script ran, interquartile range 494 instead of 524 & (2) Error-free execution does not imply a correct result \\
CLIN\_0011 & Silent & Formula stated in the prompt & Agent noticed a unit conversion in the function body and checked its output against the stated formula & (4) Silent errors become visible only against an independent check \\
BIO\_0067 & Silent & Agent's own assertions & Coordinates verified and correct; object failed on the order of sequence levels & (3) Additional effort cannot replace a check of correctness \\
\bottomrule
\end{tabularx}
\end{table}

\emph{Agents learn what the execution environment reveals.}
In BIO\_0054, the prompt asks for per-gene interquartile ranges with \texttt{genefilter::rowIQRs()}. Every direct LLM fails, GLM-5.2 in all three samples with \texttt{'rowIQRs' is not an exported object from 'namespace:genefilter'}.
Inside mini-SWE-agent the same model reads the error, lists the package exports, locates the unexported function with \texttt{getAnywhere()}, prints its source, learns that it expects an \texttt{ExpressionSet}, wraps the matrix accordingly and passes.
In BIO\_0047 the agent read the help page of \texttt{rowpAUCs()} before writing any code and never hit the S4 slot errors (\texttt{no slot of name "y.values"}) that ended the direct attempts by the same model.
The knowledge the direct model lacked was present in the installed package, and the error message pointed to it.

\emph{Error-free execution does not imply a correct result.}
In the same task, Grok-4.3 and Kimi K3 in mini-SWE-agent resolved the same crash differently: they replaced the requested function with \texttt{matrixStats::rowIQRs()}, which has the same name but interpolates quantiles instead of using order statistics.
The scripts ran without error; the interquartile range of CDH2 came out as 494 instead of 524.
By the only criterion the environment offered, the substitution was a success. The R ecosystem makes this easy, because packages export functions with the same names and different statistical definitions. Fig.~\ref{fig:interface}c shows a similar pattern at scale: agents got past wrong-object-type (S4) errors in 73 of 74 runs, yet 38 of the 74 ended with a silent error.

\emph{Silent errors become visible only against an independent check.}
CLIN\_0011 asks for the MDRD estimated glomerular filtration rate from creatinine given in mg/dL, with the formula written in the prompt.
By default, the admiral function \texttt{compute\_egfr()} assumes SI units and silently divides creatinine by 88.42.
Kimi K3 prompted directly used the default in all three samples; the code ran, the summary table matched and only the clinical values were wrong.
Inside mini-SWE-agent the same model printed the function body, noticed the unit conversion, recomputed the stated formula by hand and asserted that the two agreed before submitting.
The agent caught the error because the prompt gave an independent check, the formula; without it, the default value would have looked as plausible as the correct one.

\emph{Additional effort cannot replace a check of correctness.}
In BIO\_0067 (strand-aware flanking regions), GLM-5.2 in mini-SWE-agent wrote explicit assertions that its flank coordinates were correct on both strands, and they were: start, end, strand and scores are identical to the reference.
The object still failed because its sequence levels were ordered by first appearance rather than in the order of the reference \texttt{GRanges}.
Whether ordering should matter is a design choice of the checker. The case shows that the agent tested the property it judged important, not the full requirements of the object; such data-structure failures affect 14--23\% of Bioinformatics tasks in every agent setting of Supplementary Fig.~\ref{fig:taxonomy_heatmap}b.

\section{Reproducibility and source-data package}
\label{app:reproducibility}

The release package contains:
\begin{itemize}
  \item frozen benchmark manifest and task inclusion list;
  \item Dockerfile or immutable Docker image tag with R, Bioconductor and
  Pharmaverse package versions;
  \item small-subset reproduction command for evaluator smoke testing;
  \item per-figure source data files;
  \item model/API version and run-date table;
  \item archived generated code and evaluation JSONL summaries;
  \item data/code licence and DOI-backed release archive.
\end{itemize}
Runtime image: \texttt{docker.io/xihaopark/r\_code}, digest \texttt{sha256:599df2c5\ldots e01e3c14} (full digest in the release).
The release is shared privately with editors and reviewers during peer review and will be made public with a DOI on publication.

\section{Related work}
\label{app:related_work}

\textbf{Code generation benchmarks.} Large language models (LLMs) have motivated a growing number of benchmarks for evaluating code generation and programming capabilities. Typically, benchmarks such as HumanEval and MBPP assess whether models can synthesize executable programs from natural-language descriptions, primarily focusing on self-contained programming tasks~\citep{chen2021evaluating,austin2021program}. Subsequent benchmarks have expanded towards more realistic programming environments. DS-1000 evaluates data science code generation across a broad range of Python libraries, while BigCodeBench introduces more diverse function calls and complex instructions to measure practical code composition ability~\citep{lai2023ds,zhuo2025bigcodebench}. However, these benchmarks mainly evaluate general-purpose programming capability and provide limited coverage of domain-specific scientific software ecosystems. In scientific computing, correctness often depends not only on generating syntactically valid code, but also on satisfying package-specific interfaces, structured data requirements and domain-defined output conventions.

\textbf{Scientific and data science coding benchmarks.} Recent work has extended code-generation evaluation towards scientific and engineering workflows, where agents must interact with datasets, execute experiments and produce verifiable computational results. MLAgentBench evaluates language agents on machine learning experimentation tasks, requiring systems to inspect data, write code and iteratively improve experiments~\citep{huang2024mlagentbench}. MLE-bench further evaluates machine learning engineering agents through real Kaggle competitions and human-validated leaderboard performance~\citep{chan2024mlebench}. ScienceAgentBench introduces a benchmark for data-driven scientific discovery, combining executable workflows with expert evaluation~\citep{chen2025scienceagentbench}. These studies establish execution-based evaluation as a more realistic paradigm than text-level code similarity. Nevertheless, existing scientific coding benchmarks largely focus on Python-based machine learning workflows or general scientific tasks. They rarely capture the specialized computational contracts present in biomedical R ecosystems, where correctness depends on domain-specific packages, object systems and standardized analytical outputs. 

\textbf{Biomedical agents and benchmarks.} Biomedical research has recently become an important application domain for LLM-based agents. Several systems have demonstrated the ability of AI agents to retrieve biomedical information, invoke scientific tools and assist with research workflows. Coscientist demonstrated autonomous chemical research through integration of language models with laboratory tools, while ChemCrow and CheMatAgent augmented LLMs with chemistry-specific tool environments~\citep{boiko2023autonomous,bran2024augmenting,wu2025chematagent}. In computational biology, Biomni introduced a general-purpose biomedical AI agent framework that connects language models with hundreds of biomedical tools covering databases, genomics, molecular biology and cheminformatics~\citep{huang2025biomni}. Meanwhile, emerging biomedical benchmarks including BioCoder, LAB-Bench, BiomniBench, GeneBench, BixBench, BioMysteryBench and BioXArena evaluate various aspects of biomedical reasoning, tool use and executable research workflows~\citep{BioCoder,laurent2024labbench,qu2026biomnibench,li2026genebench,mitchener2025bixbench,anthropic2026biomysterybench,li2026bioxarena}. Despite these advances, systematic evaluation of biomedical R programming remains limited. Existing biomedical coding benchmarks primarily focus on Python-based bioinformatics pipelines or broad biomedical reasoning tasks, while many real-world biomedical workflows rely on R ecosystems such as Bioconductor and Pharmaverse~\citep{Huber2015Bioconductor,pharmaverse}. These ecosystems introduce unique challenges, including S4 object structures, package-specific APIs, statistical workflow conventions and CDISC-style output schemas. RBioBench addresses this gap by providing an execution-based benchmark specifically designed for biomedical R code generation.

\textbf{Scientific workflow reliability and long-horizon reasoning.} Scientific workflows are inherently multi-stage processes that require maintaining consistency across sequential analyses, intermediate representations and domain-specific objectives. Unlike isolated code generation tasks, successful scientific automation requires agents to plan appropriate procedures, preserve contextual constraints throughout execution and verify intermediate results before producing final results. Recent advances in agent architectures have emphasized interleaving reasoning traces with external actions, enabling models to interact dynamically with environments during problem solving~\citep{yao2023react}, while Reflexion shows that verbal self-evaluation and feedback-driven refinement can improve performance on challenging tasks~\citep{shinn2024reflexion}. Execution-based scientific and machine-learning benchmarks have adopted such multi-step agent loops~\citep{huang2024mlagentbench,chan2024mlebench,chen2025scienceagentbench,mitchener2025bixbench,li2026genebench}. Improving reliability on complex tasks has also motivated research on inference-time reasoning and adaptive computation. Scaling test-time compute has been shown to improve reasoning performance by allocating additional computation during inference, while recent studies on agentic systems suggest that effective scaling requires not only generating longer agent runs but also improving agent run selection, reflection and verification mechanisms~\citep{zhu2025scalingtesttimeagents,wan2026deepverifier}. These developments indicate that future scientific AI systems will require integrated capabilities for planning, execution and self-verification to reliably perform extended computational workflows.

\end{document}